\documentclass{aa}  

\usepackage{graphicx}
\usepackage{txfonts}
\usepackage{lipsum}
\usepackage{subcaption}         
\usepackage{lscape}             
\usepackage{placeins}           
                                
\usepackage{hyperref}
 \def\gaia{\textit{Gaia}\xspace}
\def\gdr3{\textit{\gaia}~DR3\xspace}

\begin{document}

\defcitealias{roman_rotac2025}{Roman Committees 2025}

   \title{\gaia Data Release 4: A galactic census of stellar magnetic activity  }

   \subtitle{}


\author{
E.~Distefano\inst{1} \thanks{Corresponding author: \email{elisa.distefano@inaf.it}}
\and A.\,C.~Lanzafame\inst{1,2}
\and A.\,F.~Lanza\inst{1}
\and S.~Messina\inst{1}
\and I.~Pagano\inst{1}
\and M.~Audard\inst{3}
\and C.~Chaudet\inst{4}
\and N.~Chornay\inst{4}
\and B.~Holl\inst{3,4}
\and G.~Jevardat~de~Fombelle\inst{4}
\and N.~Mowlavi\inst{3}
\and K.~Nienartowicz\inst{4,5}
\and L.~Rimoldini\inst{4}
\and P.~Garc\'ia-Lario\inst{6}
\and P.~Gavras\inst{7}
\and D.\,W.~Evans\inst{8}
\and M.~Riello\inst{8}
\and L.~Eyer\inst{3}
}

\institute{
INAF - Osservatorio Astrofisico di Catania,
Via S. Sofia 78, 95123 Catania, Italy
\and
Universit\`a degli Studi di Catania, Sezione Astrofisica,
Dipartimento di Fisica e Astronomia,
Via S. Sofia 78, 95123 Catania, Italy
\and
D\'epartement d'astronomie, Universit\'e de Gen\`eve,
Chemin Pegasi 51, 1290 Versoix, Switzerland
\and
D\'epartement d'astronomie, Universit\'e de Gen\`eve,
Chemin d'Ecogia 16, 1290 Versoix, Switzerland
\and
Sednai S\`arl, Geneva, Switzerland
\and
European Space Agency (ESA), European Space Astronomy Centre (ESAC),
Camino bajo del Castillo s/n, Urbanizacion Villafranca del Castillo,
Villanueva de la Ca\~nada, 28692 Madrid, Spain
\and
Starion for European Space Agency (ESA),
Camino bajo del Castillo s/n, Urbanizacion Villafranca del Castillo,
Villanueva de la Ca\~nada, 28692 Madrid, Spain
\and
Institute of Astronomy, University of Cambridge,
Madingley Road, Cambridge CB3 0HA, United Kingdom
}

   \date{Received 22 September 2026 / Accepted 10 November 2026}

 
  \abstract
   {Magnetic activity is a fundamental manifestation of stellar dynamos and plays a key role in stellar evolution, angular momentum loss, and the environments of exoplanets. The long baseline and homogeneous multi-band photometry of \gaia\ enable investigations of stellar magnetic variability on timescales ranging from stellar flares to magnetic activity cycles.}
   {We present the \gaia DR4 catalogue of stellar magnetic variability, which provides the largest homogeneous census of stellar rotation, magnetic activity cycles, stellar flares, and colour variability assembled to date.} 
   {The \gaia\ epoch photometry in the $G$, $G_{\rm BP}$, and $G_{\rm RP}$ bands was analysed with an upgraded version of the \gaia rotational-modulation pipeline. Relative to \gaia DR3, the processing was extended to detect candidate magnetic activity cycles and stellar flares, and the rotational-modulation analysis was refined to improve the completeness and reliability of the derived periods. Period searches were also performed on \gaia radial-velocity time series for a subset of sources.}
   {The catalogue contains 17\,018\,280 photometric rotation periods, 3\,118\,934 candidate magnetic activity cycles, 89\,355 flaring stars, and 52\,840 radial-velocity periods. It also provides activity diagnostics, colour--brightness correlation coefficients, and quality indicators for constructing tailored samples. Comparisons with independent measurements support the reliability of the published products. The unprecedented statistical power of the catalogue reveals that the period--amplitude diagram forms a continuous distribution structured by two characteristic transition amplitudes, accompanied by systematic variations in the colour--brightness correlation. The catalogue also confirms the existence of a substantial population of blueing variables and provides practical diagnostics for reducing contamination from eclipsing binaries.}
{The \gaia DR4 catalogue provides the first homogeneous Galactic-scale characterisation of stellar magnetic variability, combining rotation periods, candidate magnetic activity cycles, flare detections, colour variability, and periodic radial-velocity signals within a common framework. It provides a legacy resource for studies of stellar magnetism, evolution, and exoplanet host stars.}


   \maketitle
\nolinenumbers


\section{Introduction}

The \gaia photometric time series are well suited to detecting
variability phenomena associated with solar-like magnetic activity,
that is, magnetic variability produced by the interplay between
stellar rotation, convection, and surface magnetic structures \citep{2017LRSP...14....4B}. Such
variability is observed in a broad range of late-type stars,
including main-sequence dwarfs, magnetically active binary systems
such as RS~CVn stars, and pre-main-sequence objects such as
T~Tauri stars \citep{1989ARA&A..27..351B,2005LRSP....2....8B}.

In these stars, magnetically active regions, unevenly
distributed over the stellar photosphere and composed of cool spots
and bright faculae, evolve with time and produce brightness
variations in stellar light curves \citep{2009A&ARv..17..251S,2014A&A...569A..38S}. The
timescales on which these variations occur range from a few minutes
in the case of flare events \citep{2024LRSP...21....1K} to several years in the case of
magnetic activity cycles analogous to the 11-year Schwabe cycle
observed in the Sun \citep{1995ApJ...438..269B,2023SSRv..219...54J}. On timescales of days, the light curves of
solar-like variables are typically dominated by rotational
modulation, that is, a quasi-periodic variation induced by stellar
rotation that modulates the visibility of magnetically active regions on the stellar
surface \citep[e.g.][]{2013ApJ...771..127N, 2014ASPC..485..277B}.

The \gaia mission \citep{2016A&A...595A...1G} provides photometric observations in three broad
bands ($G$, $G_{\rm BP}$, and $G_{\rm RP}$) collected over a time
baseline of several years. Although \gaia time series are sparsely
and irregularly sampled, this observing strategy enables the
investigation of stellar magnetic activity over a wide range of
timescales. Before the launch of the mission, simulations predicted
that stellar rotation periods could be successfully recovered over a
large fraction of the sky, with the recovery efficiency depending on
the \gaia scanning law and sky position
(\citealt{2012MNRAS.421.2774D}). This prediction was subsequently
confirmed by the first \gaia catalogues of solar-like variables
(\citealt{2018A&A...616A..16L};
\citealt{2023A&A...674A..20D}), which measured the rotation periods
of several hundred thousand stars from rotational modulation.
Subsequent studies showed that the same photometric time series also
enable the detection of long-term brightness variations associated
with magnetic activity cycles
(\citealt{2020AN....341..508D}) and of stellar flare events, for
which a lower limit to the released energy can be estimated
\citep{Distefano2026flare}. In addition, the simultaneous
observations in the three photometric bands allow the analysis of
correlations between magnitude and colour variations, providing
diagnostics of the relative contribution of cool spots and bright
faculae to the observed variability \citep{2023A&A...674A..20D}.

In this paper, we present the analysis of the \gaia Data Release (DR) 4 photometric
time series of solar-like variables observed in the $G$,
$G_{\rm BP}$, and $G_{\rm RP}$ bands. The pipeline developed for
DR2 and DR3 was substantially improved and extended. New modules
were introduced to detect magnetic activity cycles and stellar flare
events, and the rotational modulation module was refined to better
exploit the information content of the $G$-band photometry. In
addition, radial velocity time series obtained with the \gaia Radial
Velocity Spectrometer (RVS) were analysed for a subset of stars to
search for periodic radial velocity variations.

The target selection strategy was also revised with respect to
\gaia DR3. In the previous release, only photometric time series
with a sampling suitable for detecting rotational modulation were
processed, excluding regions of the sky characterised by inadequate
scanning-law coverage. In particular, the \gaia temporal sampling
is generally denser at intermediate ecliptic latitudes and in the
vicinity of the ecliptic poles, while it becomes sparser at other
latitudes \citep{2012MNRAS.421.2774D}. This is the case for the
original \textit{Kepler} field \citep{2010ApJ...713L..79K}, centred at an ecliptic latitude of
approximately $65$\,deg \citep{2010Sci...327..977B}.

In DR4, these selection criteria were relaxed and the time series with less favourable temporal sampling were also analysed. Although reliable rotation periods
cannot always be determined for these sources, the multi-band
photometry still provides valuable diagnostics of magnetic activity.
In particular, the simultaneous observations in the $G$,
$G_{\rm BP}$, and $G_{\rm RP}$ bands allow the determination of the
Pearson correlation coefficient $\rho_0$ between magnitude and
colour variations, while the extended temporal baseline enables the
detection of long-term magnetic activity cycles.

The combination of the extended DR4 temporal baseline, the improved
processing pipeline, and the revised target selection enabled the
characterisation of the magnetic activity properties of an
unprecedented number of stars. The resulting catalogue contains
17\,018\,280 rotation periods, 3\,118\,934 magnetic activity cycle
periods, 89\,355 flaring stars, and 52\,840 radial velocity periods.
The results of the rotational-modulation, magnetic-cycle, and
radial-velocity analyses are published in the \gaia Archive table
\texttt{gaiadr4.vari\_rotation\_modulation}, and the results of the
flare analysis are provided in
\texttt{gaiadr4.vari\_flaring\_star}. For each source, the catalogue
also provides magnetic activity indicators and quality flags that
can be used to assess the reliability of the detected rotation
periods.

The catalogue presented here provides a unique resource for studies
of solar-like magnetic activity and its connection with stellar
structure, magnetic dynamos, and exoplanet systems. Its scientific
applications span several areas of stellar astrophysics, including:

\begin{itemize}

\item Constraining models of stellar angular momentum evolution and
magnetic activity across the pre-main-sequence and main-sequence
phases through the relation between stellar rotation and magnetic
activity (e.g.
\citealt{1972ApJ...171..565S,1997A&A...326.1023B,2003ApJ...586..464B,2012A&A...539A..70E,2015A&A...584A..30L,2023ApJ...952...63G}).

\item Testing stellar dynamo models through the relation between
rotation period and magnetic activity cycle length
(\citealt{1998ApJ...498L..51B,1999ApJ...524..295S,2018A&A...616A.108B,2025MNRAS.540..668C}).

\item Investigating the occurrence and properties of stellar flares,
particularly in M dwarfs, and their implications for planetary
habitability (e.g.
\citealt{2020AJ....159...60G}).

\end{itemize}

The \gaia catalogue also provides an important complement to other large photometric surveys. For example, it provides measurements of the Pearson correlation coefficient between magnitude and colour variations ($\rho_0$) for 148\,991 \textit{Kepler} targets and magnetic activity cycle periods for 2024 of them, complementing the high-cadence, single-band photometry provided by \textit{Kepler} \citep{2010ApJ...713L..79K}. Similar synergies exist with K2 \citep{2014PASP..126..398H}, the Transiting Exoplanet Survey Satellite \citep[TESS;][]{2015JATIS...1a4003R}, and the \textit{Zwicky} Transient Facility \citep[ZTF;][]{ztftel}. In the coming years, the \gaia\ magnetic-variability catalogue will also provide a valuable complement to observations from the \textit{Vera C.\ Rubin} Observatory Legacy Survey of Space and Time  \citep[LSST;][]{2019ApJ...873..111I}, PLATO \citep[PLAnetary Transits and Oscillations of stars;][]{2025ExA....59...26R},   and the Galactic Bulge Time Domain Survey of the {\it Nancy Grace Roman} Space Telescope (\citealp{akeson2019}; \citetalias{roman_rotac2025}).

This paper is organised as follows. In Sect.~2 we describe the
processing pipeline used to analyse the \gaia DR4 photometric
time series. In Sect.~3 we validate the catalogue through
comparisons with previously published datasets and assess its
completeness as a function of ecliptic latitude. In Sect.~4 we
discuss the main properties of the catalogue, with particular
emphasis on the period--amplitude diagram, and highlight some of its
scientific applications. In Sect.~5 we summarise our conclusions. 
Appendix~A compares the rotational-modulation catalogues published
in \gaia DR2, DR3, and DR4. Appendix~B assesses the impact of binary
contamination on the rotational-modulation catalogue and presents
practical diagnostics that enable users to construct cleaner samples
tailored to their scientific applications.

\section{Method}
\label{sec:method}

The \gaia DR4 catalogue of magnetically active stars was produced using
the rotational modulation pipeline developed within the \gaia Data
Processing and Analysis Consortium (DPAC). The pipeline was first
introduced for the analysis of \gaia DR2 photometric time series
\citep{2018A&A...616A..16L} and subsequently extended and refined for
DR3 \citep{2023A&A...674A..20D}. The rotational modulation pipeline,
together with the flare detection module, is also described by
\citet{Distefano2026flare}, where the methodology adopted for the
identification of stellar flares in \gaia photometric time series was
presented and applied to the DR3 data.

The photometric input time series were obtained from the preprocessing operator chain of Coordination Unit 7 (CU7), responsible for variability analysis, as described in Sect.~15.2.3.2 of \cite{2026gdr4.reptE..15A}.
Specifically, we used the $G$-band recomputed field-of-view photometry and the $G_{\rm BP}$ and $G_{\rm RP}$ field-of-view photometry, processed up to the \texttt{ErrorRenormalizationOperator} stage (shorthand \texttt{ENRO}).

Since the core methodology remains unchanged with respect to DR3, we
do not repeat here the full description of the pipeline. Instead, we
briefly summarise the processing scheme and describe the modifications
introduced for DR4, which were primarily aimed at increasing the
completeness of the catalogue and improving the reliability of the
derived rotation periods and magnetic-activity indicators.

\subsection{Input sample selection}
\label{sec:selection}

Candidate magnetically active stars were selected by combining
astrophysical and time-series sampling criteria. Sources were first required to lie within a region of the
$(G_{\rm BP}-G_{\rm RP},M_G)$ diagram expected to contain solar-like
stars. Relative to the DR3 selection, the adopted boundaries were
expanded to include pre-main-sequence stars, which are expected to
exhibit enhanced magnetic activity and rotational variability. In
particular, we selected stars within the following colour and absolute
magnitude ranges, with both quantities expressed in magnitudes:

\noindent 

\[
\begin{cases}
0.6\,\mathrm{mag} \leq G_{\rm BP}-G_{\rm RP}<1.7\,\mathrm{mag},\\
-1.3851+4.4(G_{\rm BP}-G_{\rm RP})
<
M_G
<
2.873+3.545(G_{\rm BP}-G_{\rm RP}),
\end{cases}
\]

\noindent while for

\[
\begin{cases}
G_{\rm BP}-G_{\rm RP}\geq1.7\,\mathrm{mag},\\
2.0999+2.35(G_{\rm BP}-G_{\rm RP})
<
M_G
<
0.853+4.733(G_{\rm BP}-G_{\rm RP}).
\end{cases}
\]

The time-series sampling criteria were also revised. In DR3, the
rotational-modulation analysis was performed only for sources from
which at least one segment spanning up to 120\,d and containing at
least 12 observations could be extracted. Consequently, many stars
located in regions of the sky with unfavourable \gaia sampling,
including a large fraction of the \textit{Kepler} field, were excluded
from the catalogue.

For DR4, the maximum segment length was increased to 140\,d while
preserving the minimum requirement of 12 observations per segment.
Moreover, sources that do not satisfy this segmentation criterion are
no longer excluded from the analysis, provided that the following
conditions on the $G$ magnitude and the number of observations are
satisfied:

\[
\begin{cases}
G < 17.6\,\mathrm{mag},\\
N_{\rm obs} > 30.
\end{cases}
\]
The magnitude threshold was chosen to retain approximately 98\% of
the solar-like stars observed by the \textit{Kepler} mission while
avoiding a substantial increase in the number of faint sources with
poorly sampled photometric time series.

\subsection{Rotational modulation analysis}
\label{sec:rotmod}

The rotational-modulation pipeline adopted for \gaia DR4 follows the
methodology developed for \gaia DR3 \citep{2023A&A...674A..20D},
while retaining the period-search algorithm originally described by
\citet{2018A&A...616A..16L}. As described in
Sect.~\ref{sec:selection}, the DR4 input sample was extended to
include sources that do not satisfy the segmentation criteria adopted
in \gaia DR3. For these sources, the period search was performed only on
the full $G$-band photometric time series.

The period search was performed over the range
$0.28 \lesssim P_{\rm rot} \leq 60~\rm{d}$, as in the previous
implementations of the rotational-modulation pipeline
\citep{2018A&A...616A..16L,2023A&A...674A..20D}. The lower limit
avoids the strong alias around $0.25$\,d associated with the \gaia
scanning law, while the 60\,d upper limit was originally set to half
the 120\,d maximum segment length adopted for DR2 and DR3. The
period-search range was retained unchanged for DR4.

Whenever one or more valid segments can be extracted, the period
search was performed on both the full photometric time series and on
each individual segment. Candidate periods were grouped according to
their mutual consistency, adopting a relative tolerance of 20\%.
The group containing the largest number of mutually consistent
periods was selected, and the final rotation period was computed as the
mean of the periods belonging to this group, following the procedure
described by \citet{2018A&A...616A..16L}. In the case of multiple groups
with the same maximum number of periods, the group with the lowest
mean false-alarm probability (FAP) was selected.

Several improvements were introduced with respect to \gaia DR3:

\begin{itemize}

\item The maximum segment length was increased from 120 to
140\,d, while preserving the minimum requirement of 12 observations
per segment. This choice is motivated by recent estimates of starspot
lifetimes based on \textit{Kepler} photometry
\citep{2022ApJ...924...31B} and increases the number of sources for
which valid segments can be extracted.

\item An iterative cleaning procedure was introduced. After an
initial period determination, a sinusoidal model was fitted to the
light curve and the residuals were inspected for outliers using the
standard boxplot-whisker criterion. Measurements with residuals outside the interval $[Q_1-1.5\,\mathrm{IQR},Q_3+1.5\,\mathrm{IQR}]$
were rejected, and the period search was repeated on the cleaned time series.
Here, $\mathrm{IQR}=Q_3-Q_1$ is the interquartile range, and $Q_1$ and $Q_3$ are the first and third quartiles, respectively. This
procedure helps to retain sources in which isolated events, such as
flares, produce large deviations from an otherwise significant
rotational modulation. However, the removal of strongly deviant
points can also make some eclipsing-binary light curves appear more
sinusoidal, thereby increasing contamination by binary systems. The
impact of this contamination is quantified and discussed in
Appendix~B.

\item The period-validation criteria were revised. Different
FAP thresholds were adopted according to the
level of independent confirmation of the detected period: 0.025 for
periods confirmed by multiple analysed time-series segments and
$10^{-4}$ for periods derived from a single analysed time-series
segment. The FAP was computed using the analytical formulation of
\citet{2008MNRAS.385.1279B}, as in the previous implementations of
the rotational-modulation pipeline
\citep{2018A&A...616A..16L}.

\item The minimum phase coverage required for period validation was
increased from 40\% to 55\% of the rotational cycle. At least
one segment contributing to the final period determination was required to
satisfy this criterion, reducing the number of aliases caused by
poor phase sampling.

\end{itemize}

The adopted methodology, based on a Lomb--Scargle period search and sinusoidal modelling of the rotational modulation, provides a simplified description of stellar variability. In particular, the evolution of active regions, differential rotation, and complex spot distributions can produce non-sinusoidal or time-dependent signals that are not fully captured by this approach. The analysis of individual 140\,d segments partially mitigates these effects by allowing the rotational modulation to evolve over the observational baseline. More flexible approaches, such as Gaussian processes with quasi-periodic kernels, could provide a more realistic description of stellar variability. However, their application to \gaia photometric time series is complicated by the sparse and highly irregular temporal sampling, with gaps of several tens of days between groups of observations. Under these conditions, the additional model parameters may be poorly constrained, and a more flexible description of the variability would not necessarily lead to more reliable rotation periods. Together with the substantially higher computational cost, these considerations favour the simpler approach adopted for the analysis of millions of sources.
The reliability criteria adopted for the published rotation periods are described in the following subsection.

\subsection{Catalogue samples}
\label{sec:samples}

The \gaia DR4 rotational-modulation catalogue can be divided into three
samples according to the level of independent confirmation of the
detected rotation period. The `Gold' sample comprises 7\,465\,988 sources for which the
final rotation period is independently recovered, within the adopted
20\% relative tolerance, in at least two 140\,d segments, and represents
the highest-confidence sample.
The `Silver' sample comprises 3\,988\,413 sources for which the
final rotation period is recovered in a single 140\,d segment.
The `Bronze' sample initially comprises 10\,815\,582 sources for
which the rotation period is detected only in the full photometric time
series and therefore lacks independent confirmation from the segmented
analyses. After the additional cleaning procedure described in
Sect.~\ref{sec:Bronze_cleaning}, 5\,563\,879 sources are retained in the
published Bronze sample. The Gold, Silver, and published Bronze samples together comprise
17\,018\,280 sources in the final rotational-modulation catalogue.

The published catalogue does not include an explicit flag identifying
the Gold, Silver, and Bronze samples. However, the three samples can be
uniquely reconstructed from the released rotational-modulation
parameters. The SQL queries and example Python scripts used for this
purpose are provided in the companion GitHub repository.

\subsection{Cleaning of the Bronze sample}
\label{sec:Bronze_cleaning}

\begin{figure*}
\centering
\includegraphics[width=\textwidth]{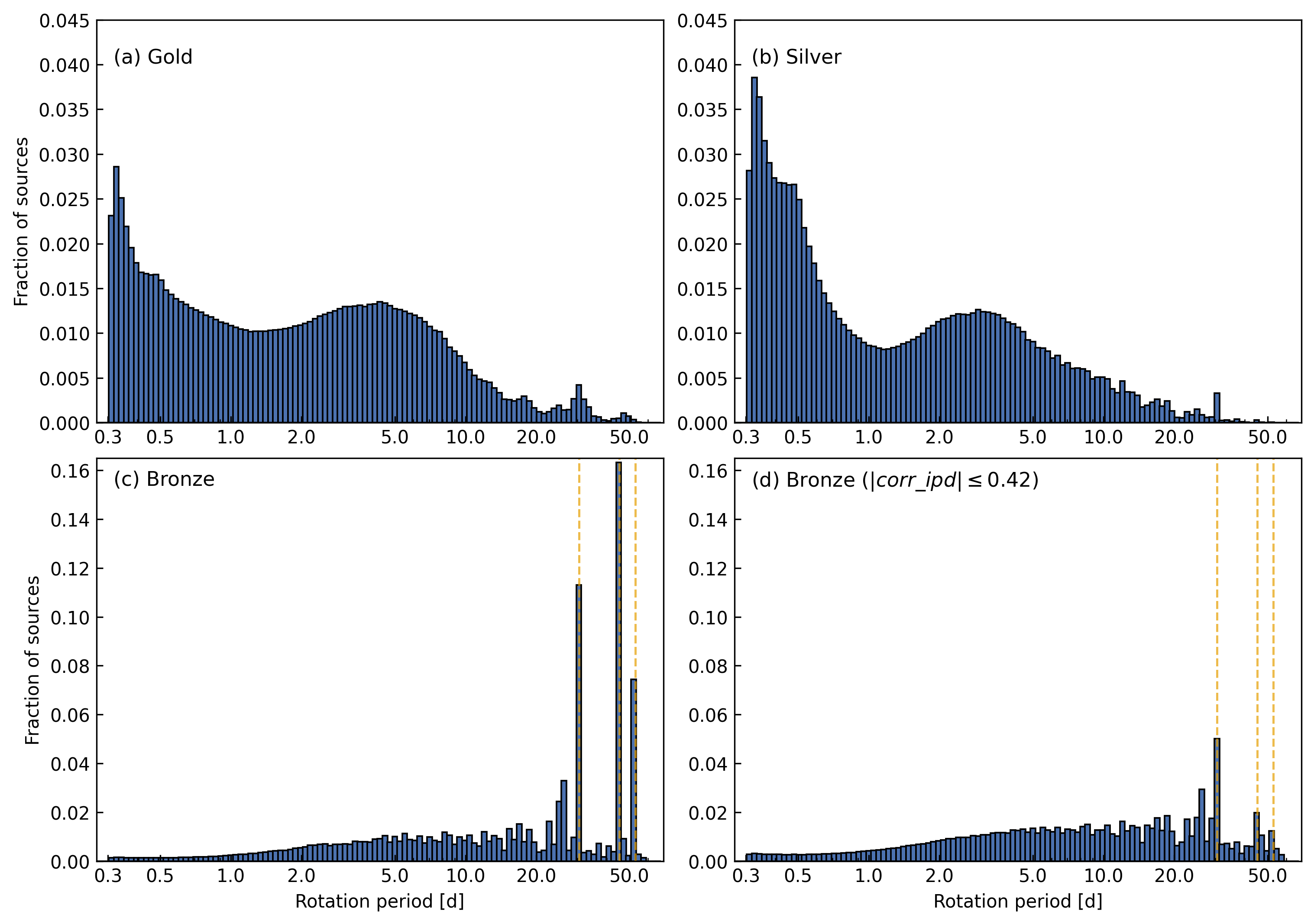}
\caption{Rotation-period distributions of the Gold (a), Silver (b),
Bronze (c), and published Bronze (d) samples. The dashed vertical lines
indicate the principal scanning-law-related periods discussed in the
text ($\approx30.9$, $\approx41.5$, and $\approx53.7$\,d).
Different y-axis ranges are used for the upper and lower panels.}
\label{fig:period_distro}
\end{figure*}

Period searches in \gaia\ time series are known to produce spurious
detections clustered around characteristic periods associated with the
scanning law \citep{2023A&A...674A..25H}. In the DR4
rotational-modulation sample, the most prominent of these features
occur at approximately $30.9$, $41.5$, and $53.7$\,d.
Figure~\ref{fig:period_distro} compares the rotation-period
distributions of the Gold, Silver, and Bronze samples and shows that
the incidence of these features strongly depends on the level of
independent confirmation of the detected period.

The Gold sample shows no prominent excesses at these characteristic
periods. In the Silver sample, only weak residual excesses are visible,
each involving less than 1\% of the sources. In contrast, the Bronze
sample shows prominent peaks at the same periods, indicating a
substantially larger contribution from spurious detections. We
therefore applied an additional cleaning procedure to the Bronze sample,
while no analogous filtering was applied to the Gold or Silver
samples.
To reduce this contamination, we investigated several quality
indicators available in the \gaia\ archive. Among those tested, the
image parameter determination (IPD) correlation indicator, available
in the \texttt{phot\_g\_corr\_ipd} column of the
\texttt{gaiadr4.spurious\_signals} table and hereafter denoted by
$\mathrm{corr}{\mathrm{ipd}}$, provided the best compromise between
the rejection of spurious detections and the preservation of genuine
periodic variables. This indicator is defined and described in detail by
\citet{2023A&A...674A..25H}. Large absolute values of
$\mathrm{corr}_{\mathrm{ipd}}$ are frequently associated with
problematic IPD and can introduce
artificial variability signals in the photometric time series.

The threshold on $|\mathrm{corr}_{\mathrm{ipd}}|$ was determined
empirically by comparing the fraction of sources rejected within
the three scanning-law peak regions with the fraction retained
outside these regions. We considered intervals of
$\pm 0.5\,\mathrm{d}$ around the characteristic periods of
approximately $30.9$, $41.5$, and $53.7\,\mathrm{d}$.
A threshold of $|\mathrm{corr}{\mathrm{ipd}}| < 0.42$
removes approximately 90\% of the sources within these regions,
while retaining about 69\% of the sources at other periods.
Increasing the rejection fraction to 95\% would require a
substantially more stringent threshold,
$|\mathrm{corr}_{\mathrm{ipd}}| < 0.16$, for which only about
41\% of the sources outside the affected period ranges are
retained. We therefore adopted
$|\mathrm{corr}{\mathrm{ipd}}| < 0.42$ as a compromise between
suppressing the scanning-law features and limiting the loss of
sources at other periods. The bottom-right panel of
Fig.~\ref{fig:period_distro} illustrates the effect of this
filtering: the scanning-law peaks are strongly suppressed while
the overall shape of the period distribution is preserved.

Of the 10\,815\,582 sources in the initial Bronze sample,
5\,300\,829 satisfy the adopted
$|\mathrm{corr}_{\mathrm{ipd}}| < 0.42$ criterion.
An additional 263\,050 sources that do not satisfy this
criterion are nevertheless retained because they are identified
as activity-cycle candidates. The periods associated with these
cycles lie in a frequency range that is much less affected by
the scanning-law-related spurious signals considered here.
The final published Bronze sample therefore comprises
5\,563\,879 sources.

\begin{figure*}
\centering

\includegraphics[width=\textwidth]{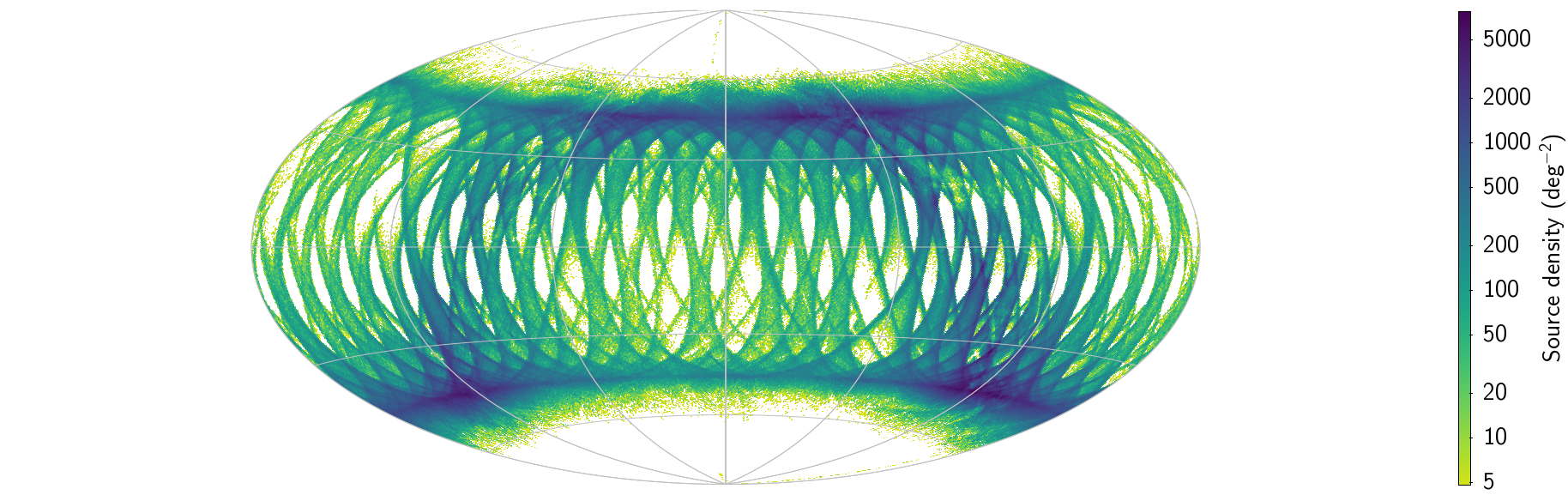}
\vspace{4mm}

\includegraphics[width=\textwidth]{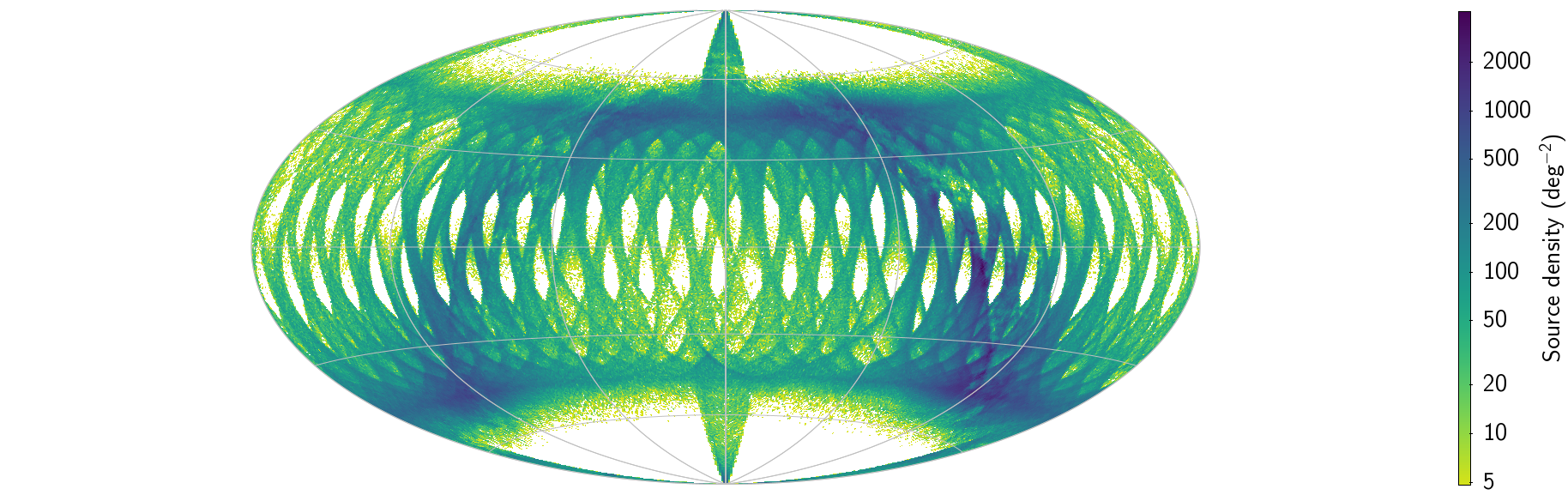}

\vspace{4mm}

\includegraphics[width=\textwidth]{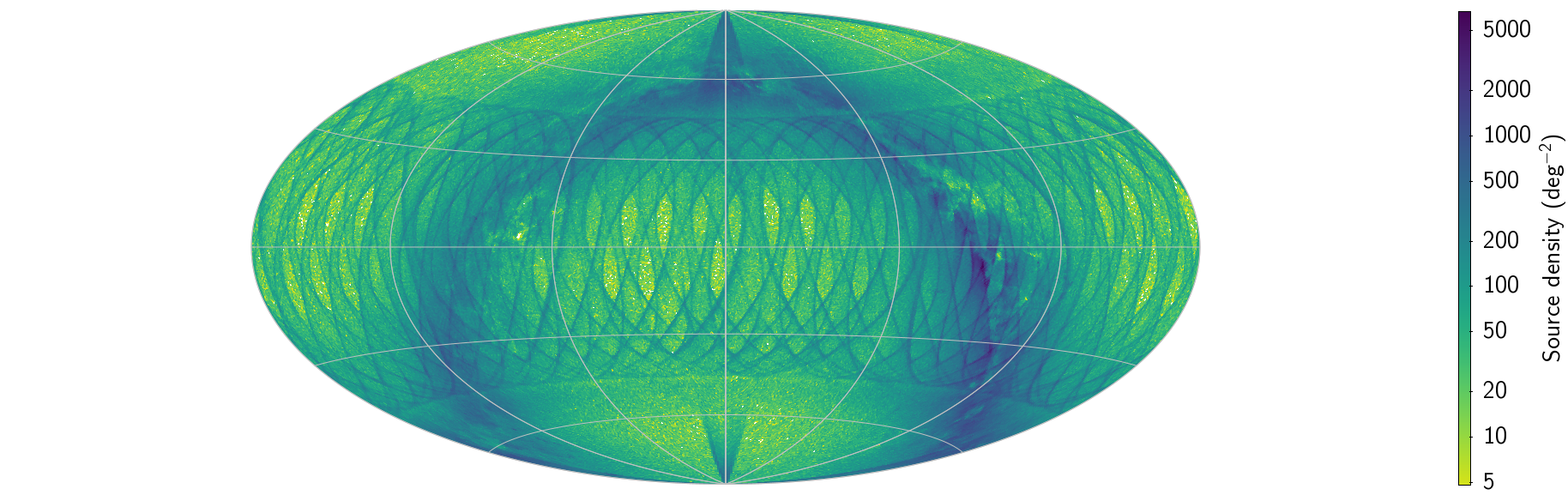}

\caption{Sky distributions in ecliptic coordinates of the Gold (top),
Silver (middle), and published Bronze (bottom) samples. The latter includes only the Bronze sources retained after
the cleaning procedure described in Sect.~\ref{sec:Bronze_cleaning}.} 
\label{fig:sky_samples}

\end{figure*}

The sky distributions of the Gold, Silver, and published Bronze
samples are shown in Fig.~\ref{fig:sky_samples}. The Gold and Silver
samples clearly reflect the non-uniform \gaia\ scanning law because
they require the extraction of one or more valid 140\,d segments
containing at least 12 observations. Consequently, they are
preferentially concentrated around ecliptic latitudes
$\beta \approx \pm45$\,deg, where the number of observations is
largest, and become progressively depleted towards the ecliptic
poles.

The Gold sample is almost absent in the vicinity of the ecliptic
poles. In these regions, the \gaia\ sampling generally allows the
extraction of only a single valid segment, typically corresponding to
the initial ecliptic pole scanning law  phase. As a consequence,
sources located close to the ecliptic poles cannot satisfy the Gold
requirement of two independent segment detections and are instead
represented in the Silver and Bronze samples.

Outside the ecliptic-pole regions, the Gold and Silver samples show
similar sky distributions, both reflecting the non-uniform \gaia
scanning law. Indeed, both samples are preferentially found in regions
where the photometric sampling allows the extraction of at least two
valid 140\,d segments containing at least 12 observations. The
distinction between the two samples is then determined by the
repeatability of the detected rotation period: Gold sources exhibit a
significant period in at least two independent segments, whereas
Silver sources show a significant detection in only one segment.
In contrast, the published Bronze sample is much less affected by this
selection effect because its rotation periods are derived exclusively
from the full photometric time series and therefore do not require the
extraction of valid 140\,d segments.

\subsection{Photometric activity indicators}
\label{sec:activity_indicators}

The catalogue provides two complementary families of photometric
activity indicators. The first is based directly on the observed
photometric variability, while the second is derived from the
amplitudes of the sinusoidal models fitted to the light curves. The two
families were computed independently for each 140\,d segment and for
each \gaia passband, denoted here by
$X\in\{G,G_{\rm BP},G_{\rm RP}\}$.

The first family is based on the percentile activity index,
\begin{equation}
A_{{\rm perc},X}=m_{95{\rm th},X}-m_{5{\rm th},X},
\end{equation}
where $m_{95{\rm th},X}$ and $m_{5{\rm th},X}$ are the 95th and 5th
percentile magnitudes measured in passband $X$, respectively. This
quantity provides a robust estimate of the photometric variability
amplitude while remaining relatively insensitive to isolated
outliers. It is conceptually similar to the percentile-based
variability metric introduced by \citet{2011AJ....141...20B} for
\textit{Kepler} light curves, although their metric was defined in
relative flux rather than magnitude and over a different time
baseline.

The activity indices are computed for every analysed segment and for
the full \gaia time series in each \gaia passband. Several summary
statistics, including the minimum, mean, maximum, and full-time-series
activity indices, can be readily derived from these values. For
convenience, the catalogue directly provides the maximum segment
activity index in the $G$ band. Example Python scripts for deriving
the remaining quantities are available in the companion GitHub
repository.

The second family is based on the amplitudes of the sinusoidal models.
For each segment contributing to the determination of the rotation
period, the light curve in passband $X$ is modelled as
\begin{equation}
m_X(t)=c_{0,X}
+c_{{\rm sin},X}\sin\!\left(\frac{2\pi t}{P}\right)
+c_{{\rm cos},X}\cos\!\left(\frac{2\pi t}{P}\right),
\end{equation}
where $P$ is the rotation period and $c_{0,X}$, $c_{{\rm sin},X}$, and
$c_{{\rm cos},X}$ are the fitted coefficients. The corresponding
fitted amplitude is
\begin{equation}
A_{{\rm fit},X}
=2\sqrt{c_{{\rm sin},X}^{2}+c_{{\rm cos},X}^{2}}.
\end{equation}

The fitted amplitudes are therefore available for all three \gaia
passbands. For convenience, the catalogue directly provides the
minimum, mean, and maximum fitted amplitudes in the $G$ band. The
corresponding quantities for the $G_{\rm BP}$ and $G_{\rm RP}$ bands
can be readily derived from the published sinusoidal coefficients.

For Bronze sources, only one fitted amplitude is available,
corresponding to the sinusoidal model fitted to the full photometric
time series. Consequently, the minimum, mean, and maximum fitted
amplitudes are identical.

Unlike the percentile-based activity indices, which measure the total
photometric variability within a segment, the fitted amplitudes trace
only the periodic component associated with stellar rotation.
Together, these two sets of indicators provide complementary insights
into the overall level of stellar magnetic activity and the amplitude
of its rotational modulation.

\subsection{Flare detection}
\label{sec:flare_method}

Flare events were identified using the \gaia DPAC flare-detection
pipeline described in detail by \citet{Distefano2026flare}.
Candidate flare events were first identified using two complementary
approaches. The first detected photometric outliers that deviated from
the best-fitting linear relation between the $G$-band magnitude and
the simultaneous $G_{\rm BP}-G_{\rm RP}$ colour within each analysed
segment (as described in \citealt{Distefano2026flare}).
The second identified outliers from the sinusoidal model describing
the rotational modulation whenever a significant rotation period
was detected. The resulting candidates were subsequently validated
through a series of photometric consistency tests, including the
statistically significant brightening and simultaneous blueing
expected during stellar flares.

The detection of flares is strongly affected by the highly non-uniform
temporal sampling of \gaia. Each photometric point corresponds to a
transit of the source across the \gaia\ focal plane, during which
quasi-simultaneous measurements in the $G$, $G_{\rm BP}$, and
$G_{\rm RP}$ bands are acquired, with individual CCD integration
times of approximately 4.4\,s.
Consecutive transits can be separated by approximately 106.5\,m
or 4.2\,h, while longer gaps of days to weeks occur between
groups of observations, depending on the scanning law and the
position of the source on the sky \citep{2005MNRAS.361.1136E,2012MNRAS.421.2774D}.
Although some flare events can therefore be sampled by multiple
closely spaced observations, the sparse temporal coverage generally
prevents a detailed reconstruction of their evolution.

A key step of the validation procedure was the estimation of the
stellar quiet state at the epoch of the candidate event. When a
significant rotation period was detected in the corresponding
segment, the quiet state was defined by the sinusoidal model
evaluated at the flare epoch. Otherwise, it was approximated by
the clipped mean photometry of the corresponding segment after
excluding the candidate outliers.

The flare amplitudes reported in the
\texttt{gaiadr4.vari\_flaring\_stars} catalogue table are measured with
respect to the adopted quiet-state model in the three \gaia
photometric bands. Amplitudes derived from the sinusoidal model
are generally more reliable because they account for the
rotational variability of the star, whereas amplitudes measured
relative to the mean segment properties are affected by larger
uncertainties \citep{Distefano2026flare}. The catalogue therefore
includes a flag identifying the adopted quiet-state model for
each flare event.

Since an observation in which a flare is detected can sample
any phase of its evolution, the reported flare amplitudes
should be regarded as lower limits to the true flare amplitudes.
In addition, \citet{Distefano2026flare} describe a method for
estimating lower limits to flare temperatures and energies.
Unlike the flare amplitudes, these quantities are not included
in the \texttt{gaiadr4.vari\_flaring\_stars} table, but can be derived
using the Python scripts available in the companion GitHub
repository (Sect. \ref{sec:availability}).

\subsection{Colour--magnitude correlation analysis}
\label{sec:colorbrightness}

The \gaia\ photometric time series were also analysed to characterise the correlation between brightness and colour variations. For each source and for each time-series segment, a robust linear regression was performed between the $G$ magnitude and the $G_{\rm BP}-G_{\rm RP}$ colour measurements, and the slope and intercept of the best-fitting straight line were estimated (see \citealt{2018A&A...616A..16L} for details of the regression algorithm).

For each segment, the Pearson correlation coefficient $r_0(G,G_{\rm BP}-G_{\rm RP})$ and its associated $p$ value were also computed. Positive values of $r_0$ indicate that the source becomes redder as it fades, whereas negative values indicate that it becomes bluer as it fades. Values close to zero correspond to weak or absent colour--magnitude correlations. All these quantities were computed only
for segments containing at least 12 epochs with valid measurements in
all three \gaia\ photometric bands.

The segment-by-segment values of the regression parameters and
correlation statistics are published in the catalogue through the
following arrays:

\begin{center}
\begin{tabular}{l}
\texttt{segments\_color\_mag\_slope},\\
\texttt{segments\_color\_mag\_intercept},\\
\texttt{segments\_correlation\_coefficient},\\
\texttt{segments\_correlation\_significance}.
\end{tabular}
\end{center}
These quantities are provided for all analysed segments, including
those for which no significant rotational modulation period is
detected.

The published arrays can be combined to derive global descriptors of the colour--magnitude behaviour of individual sources, including the overall strength, statistical significance, and temporal stability of the correlation across the \gaia observing interval. Example Python scripts illustrating these calculations from the published arrays are provided in the companion GitHub repository.

\subsection{Activity cycle detection}
\label{sec:cycles_method}

Long-term photometric variability associated with magnetic activity cycles was searched for using the full \gaia\ $G$-band time series of each source, which provides the highest signal-to-noise ratio among the three \gaia\ photometric bands. Unlike the rotational-modulation analysis, which was performed on individual time-series segments, the cycle search exploited the entire observational baseline to identify quasi-periodic variations in the mean brightness level.

Candidate cycle periods were identified using a generalised Lomb--Scargle periodogram \citep{2009A&A...496..577Z}. The search was restricted to periods between 200\,d and $0.75\,T$, where $T$ is the total duration of the observations. The lower limit reduces contamination from spurious periods introduced by the \gaia\ scanning law, in particular the well-known feature around $\sim182$\,d \citep{2023A&A...674A..25H}.

The DR4 photometric time series span 1866\,d, corresponding to a maximum searched period of approximately 1400\,d. The upper limit of $0.75\,T$ allows approximately 1.3 cycles to be sampled over the observational baseline. Although at least two complete cycles are generally preferable for establishing a reliable periodicity, we adopted this less restrictive threshold to retain potential long-period activity cycles. Periods approaching this upper limit should therefore be interpreted with caution, as stochastic long-term variability or secular trends cannot be ruled out.

For each detected cycle candidate, the pipeline determined the
best-fitting sinusoidal model and estimated the cycle period
(\texttt{cycle\_period}), its uncertainty
(\texttt{cycle\_period\_error}), and the associated FAP (\texttt{cycle\_period\_fap}). The FAP was computed
using the analytical formulation of \citet{2008MNRAS.385.1279B}.
Only candidates satisfying ${\rm FAP}<10^{-4}$ are included in the
catalogue, while the published FAP values allow users to adopt more
conservative selection criteria when constructing high-confidence
samples.

\begin{figure}
\centering
\includegraphics[width=80mm]{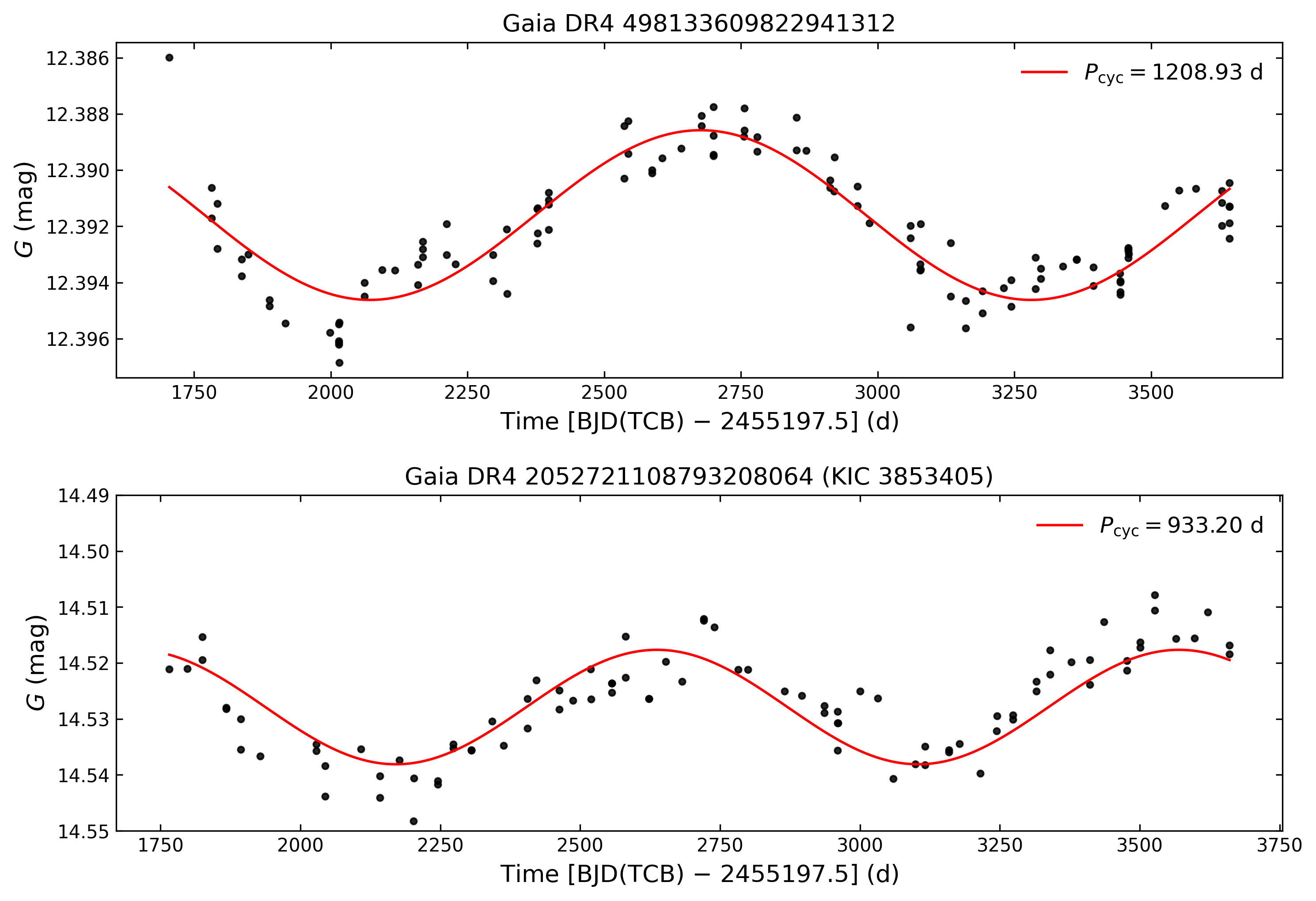}
\caption{
Examples of sources showing long-term photometric modulation attributed
to magnetic activity cycles. The two panels correspond to two different
individual sources. The $G$-band time series are shown together with the
best-fitting sinusoidal models (solid curves). No significant rotational
modulation is detected for either source. The source shown in the lower
panel, Gaia DR4 2052721108793208064 (KIC 3853405), was also observed by
the \textit{Kepler} mission \citep{2010Sci...327..977B}.
}
\label{fig:cyclesnoper}
\end{figure}

\begin{figure*}
\centering
\includegraphics[width=0.48\textwidth]{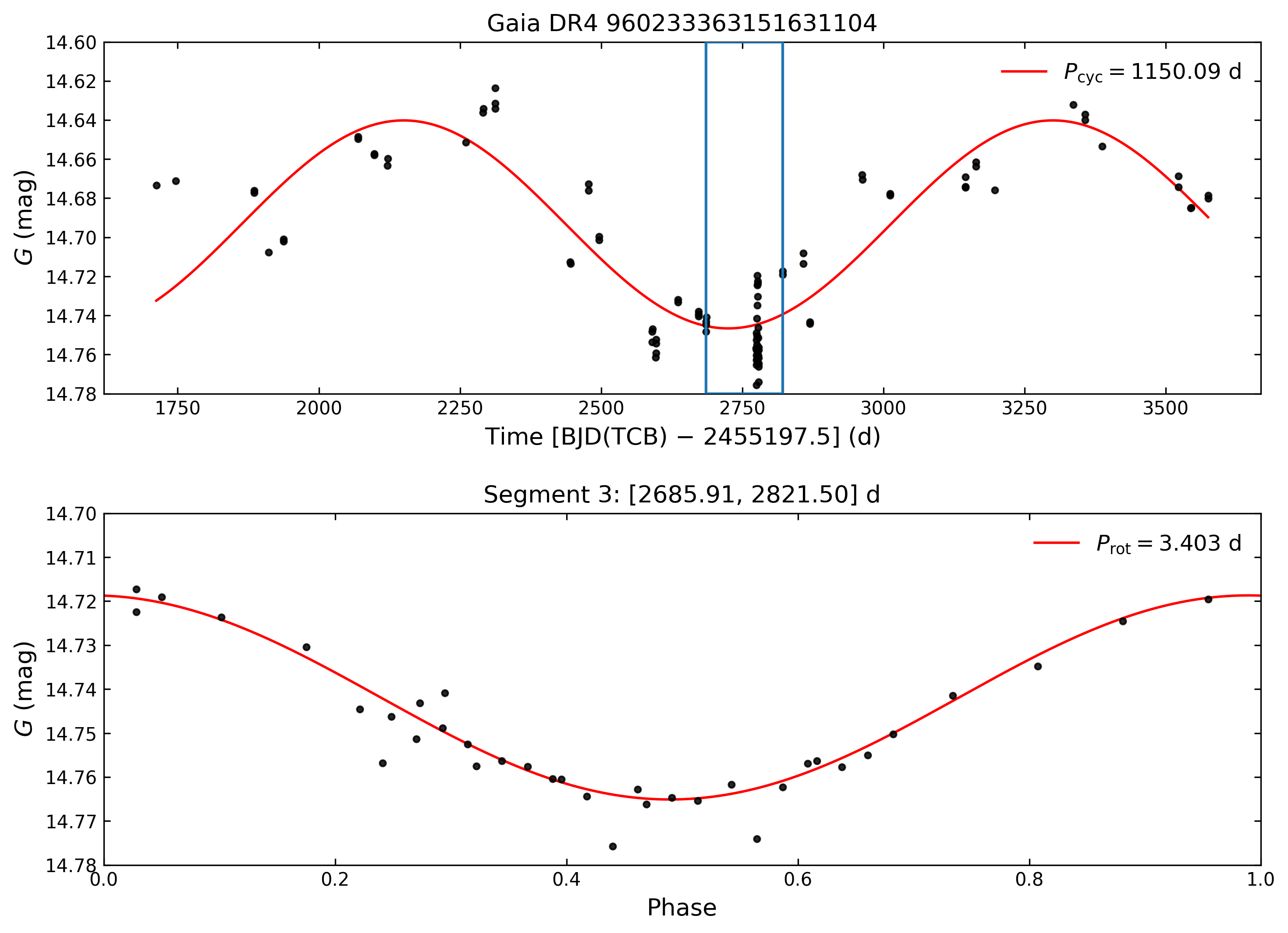}
\hfill
\includegraphics[width=0.48\textwidth]{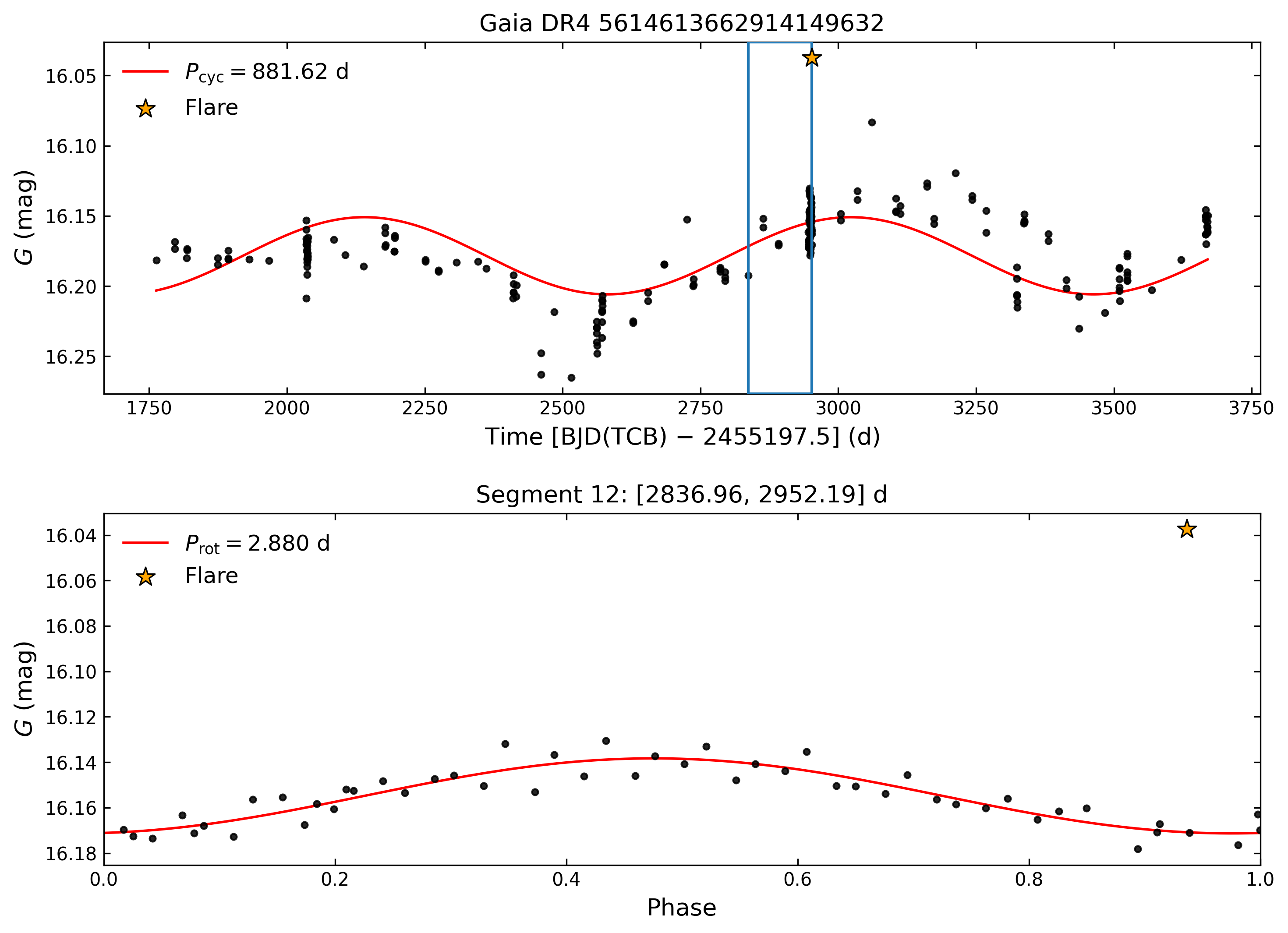}
\caption{
Examples of sources exhibiting long-term magnetic activity cycles
and rotational modulation.
\textit{Left panels}: Source with both cycle and rotational
modulation. \textit{Right panels}: Source in which a flare
event is also detected.
\textit{Upper panels}: Full $G$-band time series together
with the best-fitting sinusoidal models for the activity cycles.
The vertical blue lines delimit the segments selected for the
rotational-modulation analysis.
\textit{Lower panels}: Corresponding phase-folded light curves
of the selected segments, with the flare event highlighted in the
lower-right panel.
}
\label{fig:cycleperflare}
\end{figure*}

Figures~\ref{fig:cyclesnoper} and \ref{fig:cycleperflare}
illustrate representative examples of long-term photometric
variability detected by the pipeline.
Figure~\ref{fig:cyclesnoper} shows two sources for which only
cycle modulation was detected, including one also observed by
the \textit{Kepler} mission.
Figure~\ref{fig:cycleperflare} presents two additional sources
exhibiting both magnetic activity cycles and rotational modulation,
one of which also displays a flare event within the same
time-series segment.

\subsection{Radial-velocity period detection}

The same period-search algorithm described in
Sect.~\ref{sec:cycles_method} was also applied to the \gaia RVS
radial-velocity time series. In this case, the input data consist of the
epoch radial-velocity measurements rather than the photometric
time series. Periodicities were searched over the same period range and
using the same Lomb--Scargle analysis, FAP threshold,
and uncertainty estimation adopted for the activity-cycle search.nFor each source, the catalogue provides the detected radial-velocity
period, its uncertainty, and the associated FAP.

\section{Catalogue validation}

\subsection{Detection efficiency}
\label{sec:detection_efficiency}

The rotational-modulation analysis was applied to a pre-selected sample
of candidate late-type stars, defined through broad colour--magnitude
criteria and requirements on the time-series sampling
(Sect.~\ref{sec:selection}). Following the definition adopted for \gaia DR3, the detection efficiency
is defined as the fraction of selected sources for which the pipeline
returns a validated rotation period,
\begin{equation}
\eta=\frac{N_{\rm det}}{N_{\rm sel}},
\end{equation}
where $N_{\rm det}$ is the number of sources with a validated rotation
period and $N_{\rm sel}$ is the total number of sources selected for
the rotational-modulation analysis. This operational definition does
not distinguish between correctly recovered rotation periods and
residual spurious or incorrect detections, and not all selected sources
are necessarily expected to show detectable photometric rotational
modulation. Nevertheless, the dependence of $\eta$ on magnitude and
ecliptic latitude provides a useful empirical diagnostic of the
performance of the pipeline under different photometric and sampling
conditions.

\begin{figure}
\centering
\includegraphics[width=\columnwidth]{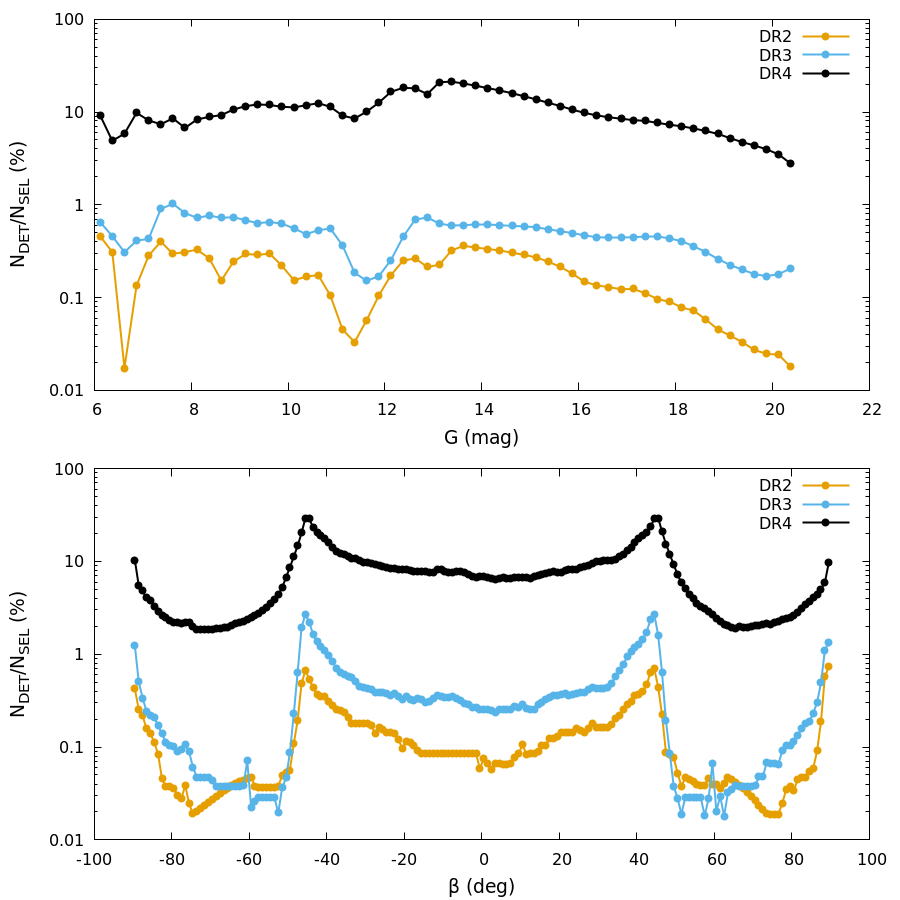}
\caption{
Detection efficiency of the \gaia rotational-modulation catalogues in DR2, DR3, and DR4 as a function of $G$ magnitude (top) and ecliptic latitude (bottom).
}
\label{fig:detection_efficiency}
\end{figure}

Figure~\ref{fig:detection_efficiency} compares the detection efficiency
achieved in DR2, DR3, and DR4 as a function of $G$ magnitude and
ecliptic latitude. Compared with the previous releases, the DR4
catalogue reaches detection efficiencies more than an order of
magnitude higher over a large fraction of the explored parameter
space. This improvement reflects both the longer observational baseline
and the enhancements introduced in the DR4 photometric processing and
period-search pipeline, demonstrating a substantial increase in the
capability of the pipeline to detect rotational-modulation signals in
the \gaia\ photometric time series.

The upper panel shows that the detection efficiency reaches its maximum at intermediate magnitudes and gradually decreases towards fainter sources as the photometric precision degrades. In the bright regime, local minima coincide with transitions across CCD gate and window-class configurations, which are calibrated independently in the photometric processing  \citep{2021A&A...649A...3R}.

The lower panel highlights the strong dependence of the detection efficiency on ecliptic latitude, reflecting the non-uniform sky coverage produced by the \gaia scanning law. The highest efficiencies occur around $|\beta|\approx45$\,deg, where the nominal scanning law provides the largest number of observations, while secondary maxima near the ecliptic poles originate from the ecliptic pole scanning law adopted during the commissioning phase of the mission \citep{2016A&A...595A...1G}. Despite the dramatic increase in detection efficiency from DR2 and DR3 to DR4, the overall shape of the distributions remains remarkably similar, indicating that the magnitude and latitude dependences are primarily driven by the \gaia observing strategy.

Finally, we note that the rotation-period recovery efficiency also
depends on the period itself. Simulations of \gaia time-series sampling
by \citet{2012MNRAS.421.2774D} showed that the recovery efficiency
decreases towards longer rotation periods.

\subsection{Sensitivity to low-amplitude rotational modulation}
\label{sec:low_amplitude_sensitivity}

\begin{figure}
\centering
\includegraphics[width=\columnwidth]{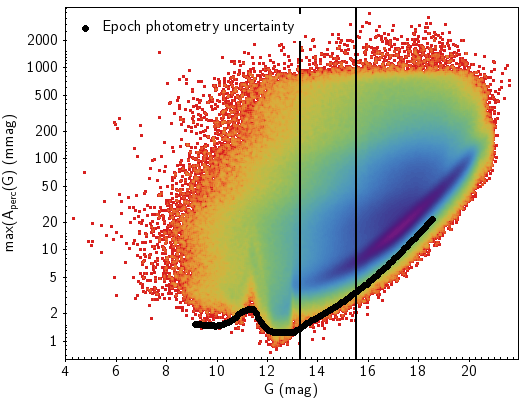}
\caption{
Maximum percentile amplitude, $\max(A_{\rm perc})$, as a function of
the mean \gaia $G$ magnitude for sources classified as rotational-modulation
variables. The colour scale represents the density of sources.
Black symbols indicate the median re-normalised uncertainties of the
Gaia $G$-band epoch photometry.
The vertical lines delimit the magnitude interval
$13.3\,\mathrm{mag}<G<15.5\,\mathrm{mag}$ adopted for the reference sample used in the
period--amplitude analysis (Sect.~\ref{sec:padiagram}).
}
\label{fig:amplitude_sensitivity}
\end{figure}

Figure~\ref{fig:amplitude_sensitivity} shows the distribution of the
maximum percentile amplitude, $\max(A_{\rm perc})$, as a function of
the mean $G$ magnitude and the median
re-normalised uncertainties of the Gaia $G$-band epoch photometry \citep{DR4-DPACP-281}.
The lower envelope of the detected amplitude distribution broadly
follows the magnitude dependence of the photometric uncertainties,
indicating that photometric precision plays an important role in
determining the sensitivity of the rotational-modulation pipeline
to low-amplitude signals.

Interestingly, the catalogue also contains sources with detected
amplitudes smaller than the typical single-epoch photometric
uncertainty. This is possible because the detection of periodic
signals relies on the combined information from multiple observations
within each time-series segment. Consequently, coherent periodic
variability can be identified even when its amplitude is smaller
than the uncertainty associated with an individual measurement.

\begin{figure}
\centering

\includegraphics[width=0.9\columnwidth]
{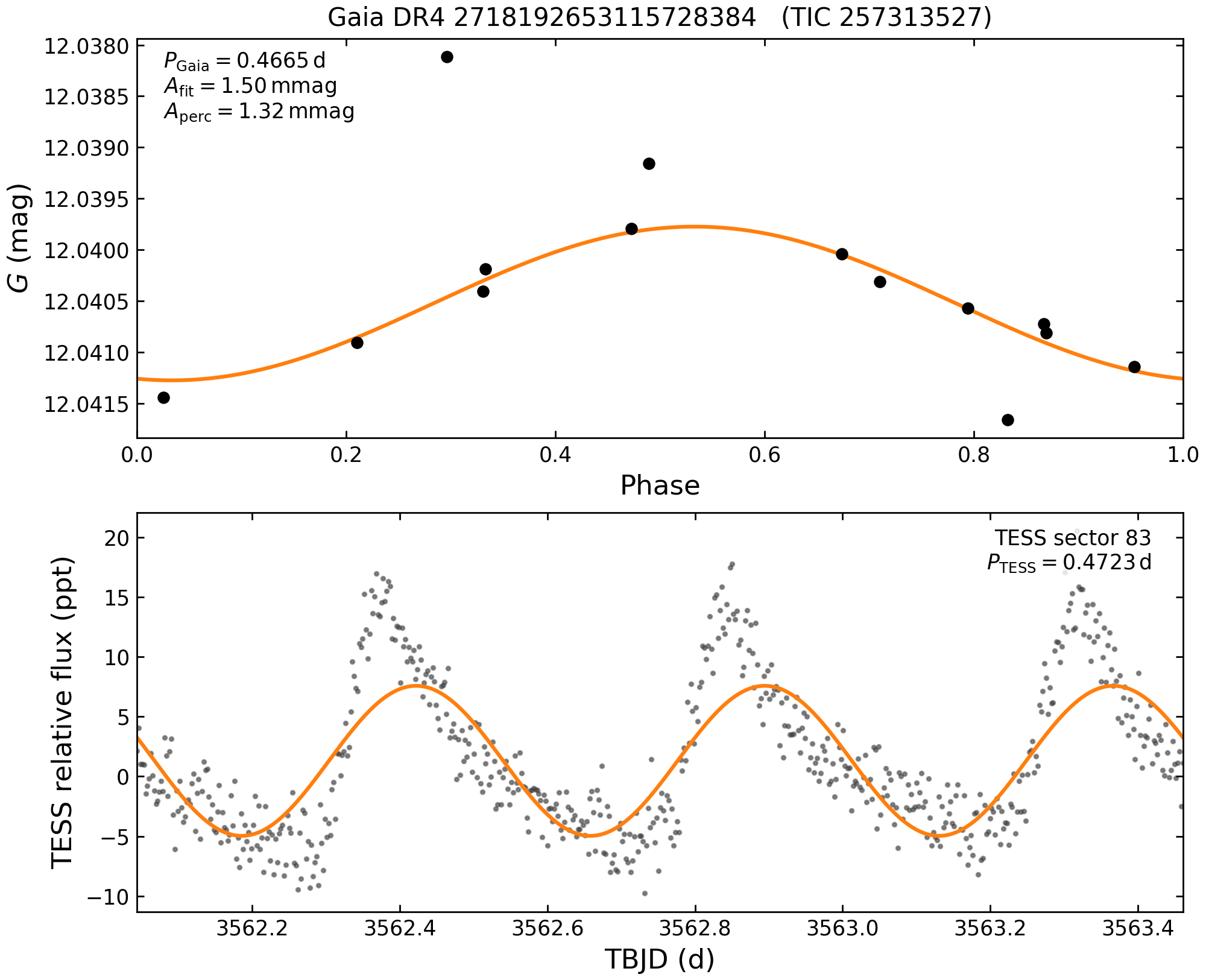}

\includegraphics[width=0.9\columnwidth]
{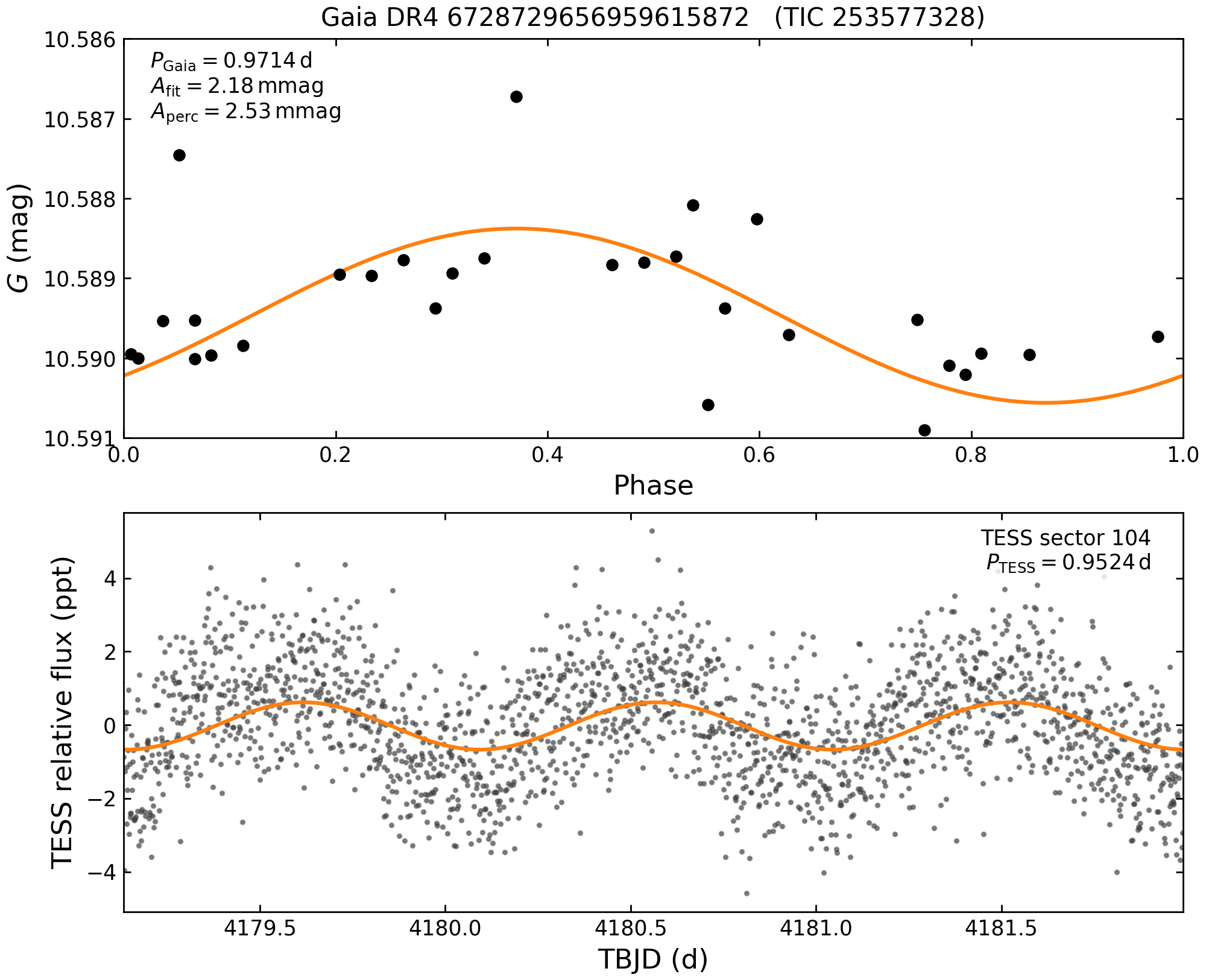}

\includegraphics[width=0.9\columnwidth]
{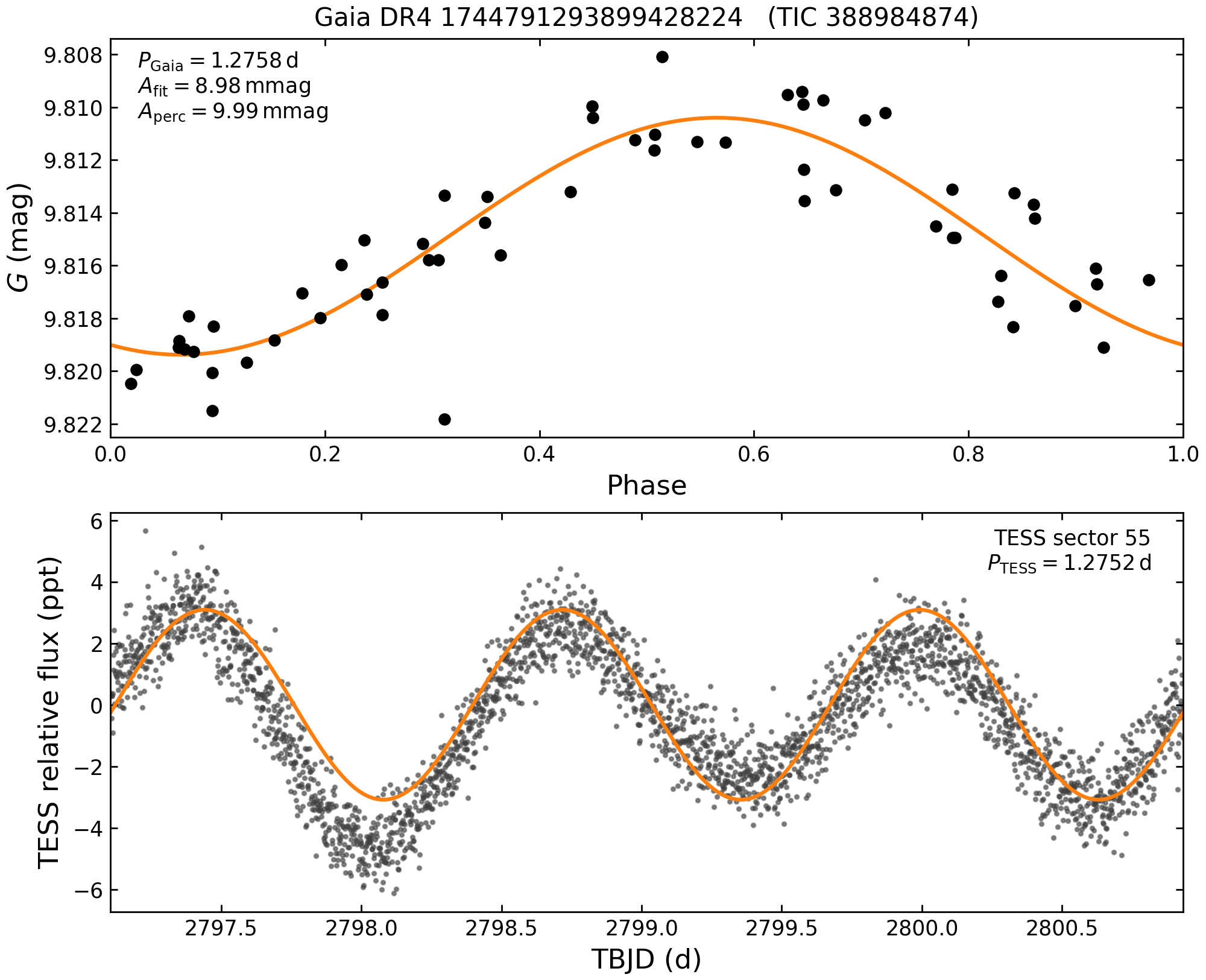}

\caption{
Examples of low-amplitude rotational modulation independently
detected in \textit{Gaia} DR4 and TESS photometry.
\textit{Upper panels}: \textit{Gaia} $G$-band photometry folded
with the periods derived by the rotational-modulation pipeline
(black symbols), together with the corresponding sinusoidal
fits (orange lines).
\textit{Lower panels}: Selected intervals of the TESS light
curves (grey symbols) and their sinusoidal models (orange lines).
Time is expressed in TESS barycentric Julian date
(TBJD = BJD $- 2457000$).
The periods derived from \textit{Gaia} and TESS, together with the
\textit{Gaia} fitted peak-to-peak ($A_{\rm fit}$) and percentile
($A_{\rm perc}$) amplitudes, are indicated in the panels.
}
\label{fig:low_amplitude_tess}
\end{figure}

To illustrate the reliability of low-amplitude detections,
Fig.~\ref{fig:low_amplitude_tess} presents three examples of
rotational-modulation signals independently detected in \gaia and
TESS photometry \citep{2026ApJS..284...75B}. The \gaia light curves are shown folded with the
periods derived by the rotational-modulation pipeline, together
with the corresponding sinusoidal fits. For TESS, we show selected
time intervals spanning approximately three rotation cycles,
which allow the periodic modulation to be clearly visualised.

The first two examples have \textit{Gaia} fitted peak-to-peak amplitudes
of only 1.50 and 2.18 mmag, respectively. Despite these small
amplitudes, the periods recovered from \textit{Gaia} and TESS are in
close agreement. The third example, with an amplitude of
approximately 9 mmag, shows an even closer correspondence
between the periods measured by the two surveys.
These examples provide independent confirmation that the \textit{Gaia}
rotational-modulation pipeline can recover genuine periodic
signals with amplitudes of only a few millimagnitudes.

\subsection{Validation against literature rotation periods}
\label{sec:lit_validation}

We validated the \gaia DR4 rotation periods through comparison with
independent measurements available in the literature. The comparison
includes periods derived from both space- and ground-based photometric
surveys, namely TESS
\citep{2024A&A...688A..93H,2025ApJS..276...57G,2026ApJS..284...75B},
K2 \citep{K2cat}, 
CoRoT \citep[Convection, Rotation and Planetary Transits; ][]{corotcat}, ASAS\citep[All Sky Automated Survey;][]{2002AcA....52..397P},
ASAS-SN \citep[All Sky Automated Survey for Supernovae;][]{2014AAS...22323603S,asassnv,asassng},
ZTF \citep{ztfcat}, HATNet \citep[Hungarian Automated Telescope Network;][]{hatnet}, and the Catalina survey
\citep{Catalina}. 

Following the validation adopted for \gaia DR3, a \gaia period,
$P_{\rm \gaia}$, was considered to agree directly with a literature
period, $P_{\rm lit}$, when

\begin{equation}
\left|
\frac{P_{\rm \gaia}-P_{\rm lit}}
     {P_{\rm lit}}
\right| < 0.2.
\label{eq:period_agreement}
\end{equation}

\noindent The 20\% tolerance allows for differences in the measured photometric
rotation period arising, among other effects, from the temporal
evolution of active regions and surface differential rotation
\citep{2017A&A...606A..58D}. Since harmonic ambiguities are also common
in photometric rotation measurements, we considered the additional
relations $P_{\rm \gaia}\approx0.5P_{\rm lit}$ and
$P_{\rm \gaia}\approx2P_{\rm lit}$. In the following, the overall
agreement fraction includes the direct and these two harmonic
relations.

\begin{figure}
    \centering
   
    \includegraphics[width=0.95\columnwidth]
    {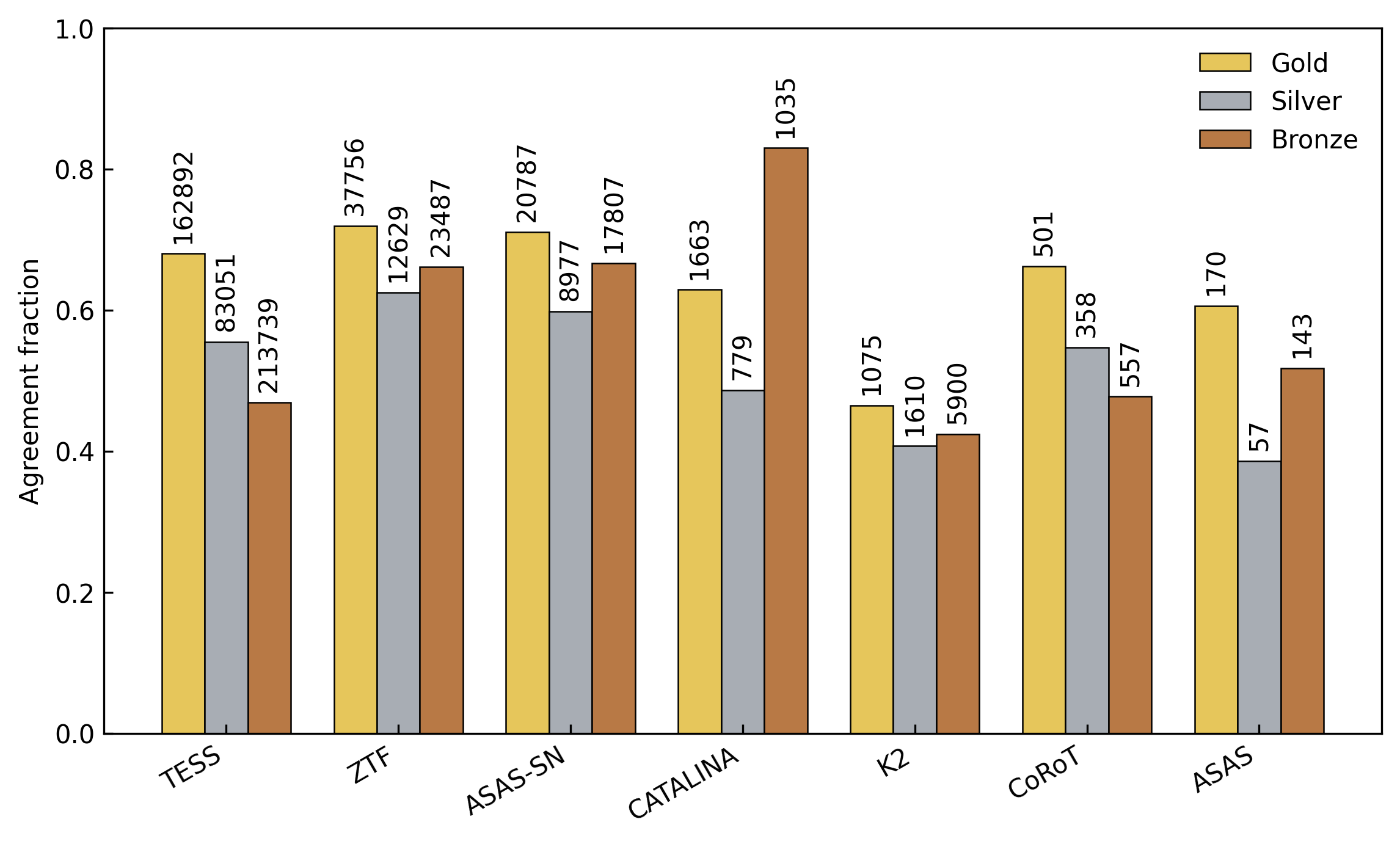}
    \caption{
    Fraction of \gaia DR4 rotation periods that agree with independent
    literature measurements for the Gold, Silver, and Bronze samples.
    Agreement includes direct matches that satisfy
    Eq.~(\ref{eq:period_agreement}) and the two harmonic relations
    $P_{\rm \gaia}\approx0.5P_{\rm lit}$ and
    $P_{\rm \gaia}\approx2P_{\rm lit}$. The numbers associated with each
    survey indicate the size of the corresponding cross-matched sample.
    }
    \label{fig:lit_match_bar}
\end{figure}

Figure~\ref{fig:lit_match_bar} shows the resulting agreement fractions
for the Gold, Silver, and Bronze samples. Considering all literature
catalogues together, approximately 69\%, 56\%, and 50\% of the
comparisons involving the Gold, Silver, and Bronze samples,
respectively, satisfy either the direct or one of the two harmonic
agreement criteria. The higher external agreement of the Gold sample,
and the progressive decrease from Gold to Silver and Bronze, provide
an independent validation of the reliability ranking defined by the
internal \gaia period-confirmation criteria.

The agreement fractions show significant variations among the
different literature surveys. Such differences are not unexpected,
since the corresponding cross-matched samples probe different stellar
populations and regions of the sky, and can have different period and
photometric-amplitude distributions. As discussed in
Sect.~\ref{sec:detection_efficiency}, the \gaia period-recovery
efficiency depends on magnitude, sky position, and rotation period.
Moreover, differences in sampling, observational baseline, and
period-recovery methods, together with the intrinsic evolution of
rotational modulation, can lead different surveys to recover different
periods for the same source. For these reasons, the agreement fractions
should not be interpreted as estimates of the fraction of correct \gaia
rotation periods, since a disagreement does not by itself establish
which period determination, if either, is incorrect.

\begin{figure*}
\centering

\begin{subfigure}{0.49\textwidth}
    \centering
    \includegraphics[width=\linewidth]{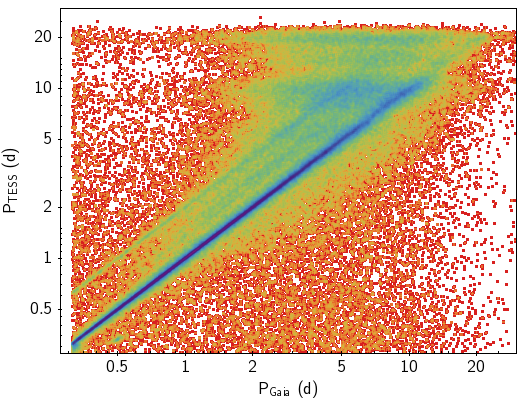}
    \label{fig:Gold_tess_density}
\end{subfigure}
\hfill
\begin{subfigure}{0.49\textwidth}
    \centering
    \includegraphics[width=\linewidth]{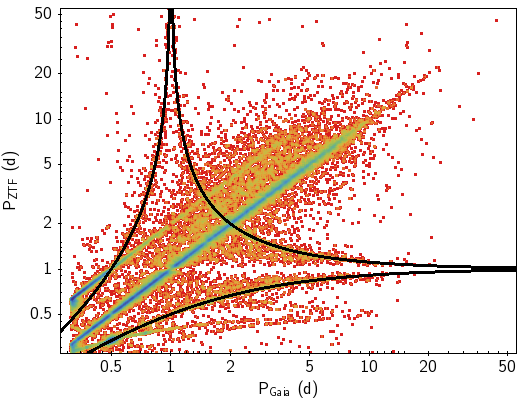}
    \label{fig:Gold_ztf_density}
\end{subfigure}

\caption{
Comparison of \gaia DR4 and literature rotation periods for
sources in the Gold sample matched with TESS (\textit{left}) and ZTF (\textit{right}).
The main diagonal corresponds to direct period agreement. The most prominent secondary sequence corresponds to
$P_{\rm external}\approx 2P_{\rm \gaia}$.
In the ZTF panel, the black curves indicate the one-day alias
relations of Eq.~(\ref{eq:ztf_alias}) for $n=1$.
}
\label{fig:Gold_density_plots}
\end{figure*}

The comparisons with TESS and ZTF shown in
Fig.~\ref{fig:Gold_density_plots} illustrate different sources of
cross-survey period discrepancies. In the \gaia--TESS comparison, the
one-to-one relation is accompanied by a prominent sequence at
$P_{\rm TESS}\approx 2P_{\rm \gaia}$, while the opposite harmonic
relation is much less evident. Such ambiguities are known to affect
period recovery in TESS data: the TARS catalogue uses a dedicated
classifier to identify and, when appropriate, correct harmonic
detections \citep{2026ApJS..284...75B}. These ambiguities were accounted
for in our validation through the
$P_{\rm \gaia}\approx0.5P_{\rm TESS}$ and
$P_{\rm \gaia}\approx2P_{\rm TESS}$ agreement criteria.

Discrepancies nevertheless remain after the principal harmonic
relations are taken into account. A similar behaviour is found in the
validation of TARS against the long-baseline \textit{Kepler} rotation periods,
where 20.3\% of the recovered TESS periods cannot be associated with
the \textit{Kepler} period or its half- or double-period harmonics
\citep{2026ApJS..284...75B}. This illustrates that residual
discrepancies can persist even when independent rotation-period
measurements are compared after accounting for the principal harmonic
relations. Similarly, the remaining discrepant \gaia--TESS periods do
not follow a single obvious systematic relation, and their origin
cannot be established from the period comparison alone.

The ZTF comparison provides a complementary case in which a substantial
fraction of the apparent discrepancies can be associated with a
specific sampling effect. As visible in
Fig.~\ref{fig:Gold_density_plots}, many \gaia--ZTF pairs outside the direct
and harmonic sequences follow the characteristic one-day alias
relations expected for ground-based observations. We describe these
relations as

\begin{equation}
\frac{1}{P_{\rm ZTF}} =
\left|
\pm\frac{1}{P_{\rm \gaia}}
\pm\frac{1}{nT_{\rm ZTF}}
\right|,
\label{eq:ztf_alias}
\end{equation}
where $T_{\rm ZTF}=1\,\mathrm{d}$ and $n=1,2$. The corresponding loci are shown
by the black curves in Fig.~\ref{fig:Gold_ztf_density}.

For the Gold sample, 72.0\% of the \gaia--ZTF pairs satisfy either the
direct or one of the two harmonic agreement criteria. An additional
17.9\% of the full Gold--ZTF sample is consistent with the alias
relations of Eq.~(\ref{eq:ztf_alias}). Thus, a direct, harmonic, or
one-day alias relation can be identified for 89.9\% of the Gold--ZTF
comparisons, leaving 10.1\% without an identified relation. The
corresponding unexplained fractions increase to 12.2\% and 19.0\% for
the Silver and Bronze samples, respectively. This trend is consistent
with the decreasing level of internal period confirmation from Gold to
Silver and Bronze.

This analysis also clarifies the distinction between the external
agreement fractions and the scanning-law-related contamination
discussed in Sect.~\ref{sec:Bronze_cleaning}. The latter refers
specifically to residual detections clustered around the characteristic
periods associated with the \gaia\ scanning law and should not be
interpreted as an estimate of the total fraction of incorrect rotation
periods. In particular, the below-percent-level contamination quoted
for the Gold and Silver samples refers specifically to these
scanning-law-related period peaks. The literature comparisons instead
probe the reproducibility of period measurements obtained from surveys
with different sampling patterns, temporal baselines, and analysis
methods.

Overall, the external comparisons support the reliability ranking of
the \gaia DR4 rotation-period samples, with the Gold sample showing the
highest degree of reproducibility. At the same time, the TESS and ZTF
comparisons illustrate why the raw cross-survey agreement fraction
cannot be directly converted into an error rate for the \gaia periods:
the origin of individual discrepancies can differ from survey to survey
and, in some cases, can be explicitly related to harmonic or sampling
effects.

Besides validating the published periods against independent
measurements, we also assessed the principal sources of astrophysical
contamination affecting the rotational-modulation catalogue. A
comparison with external variability classifications shows that
eclipsing binaries constitute the dominant source of ambiguity, while
contamination from pulsating variables is negligible. The corresponding
analysis, together with empirical statistical and morphology-based
diagnostics that allow users to reduce binary contamination according
to their scientific requirements, is presented in Appendix~B.

\subsection{Validation of magnetic-cycle periods}
\label{sec:cycle_validation}

Only a limited number of surveys provide measurements of long-term
stellar photometric variability suitable for comparison with the
\gaia DR4 magnetic-cycle periods. We compared our results with the
catalogue of photometric activity cycles identified in \textit{Kepler} light
curves by \citet{2017A&A...603A..52R}. We also considered periods
longer than 190\,d reported in the ASAS-SN
\citep{2014AAS...22323603S,asassnv,asassng} and ZTF
\citep{ztfcat} catalogues, corresponding to the lower period limit
adopted by the \gaia DR4 pipeline.

\begin{figure}
\centering
\includegraphics[width=\columnwidth]{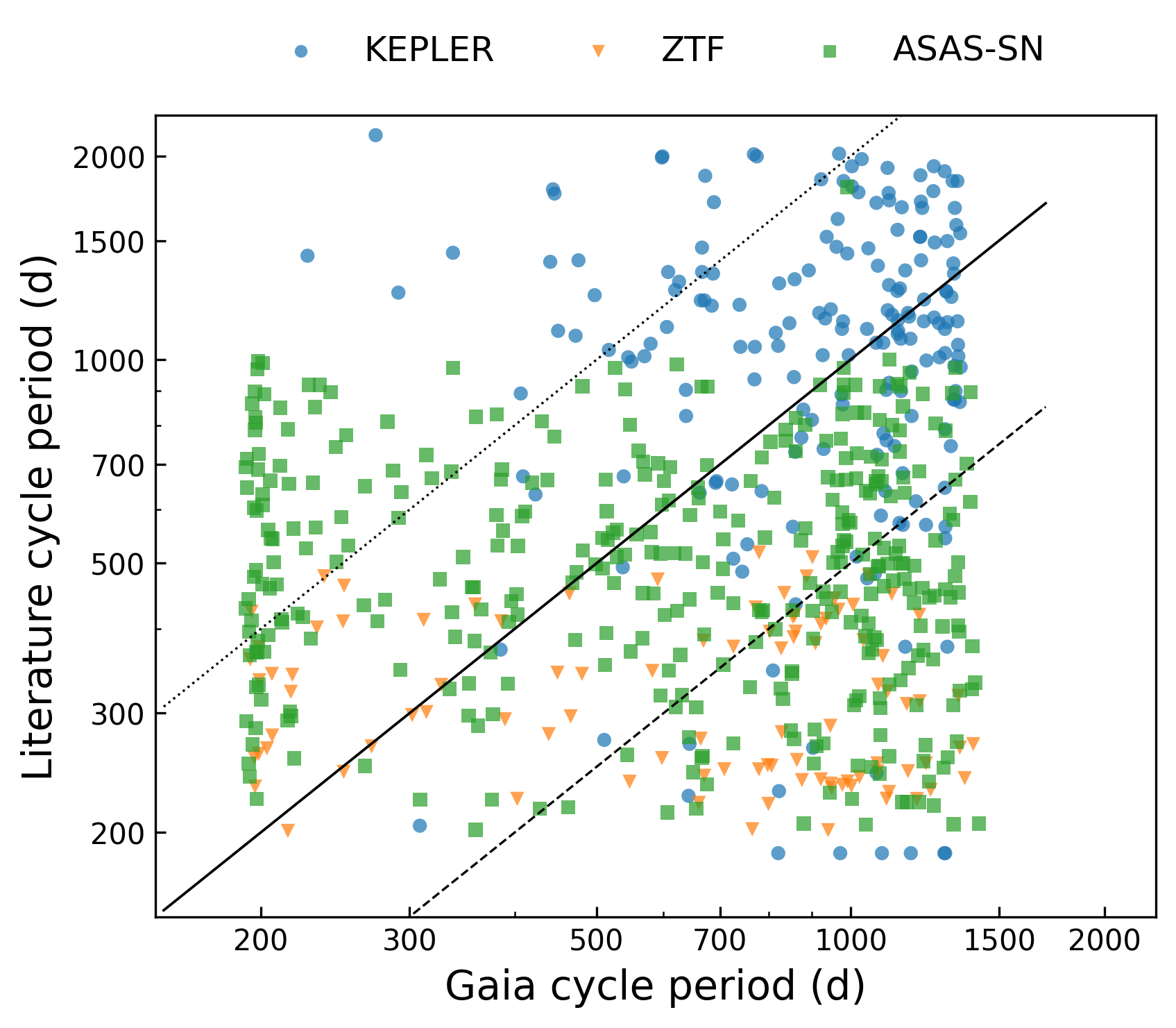}
\caption{Comparison of \gaia DR4 magnetic-cycle periods and
literature values from \textit{Kepler} (blue), ZTF (orange), and ASAS-SN
(green). The solid, dashed, and dotted lines indicate period
ratios of 1:1, 1:2, and 2:1, respectively. }
\label{fig:cycle_validation}
\end{figure}

The comparison includes 189, 97, and 372 common sources with the
\textit{Kepler}, ZTF, and ASAS-SN samples, respectively.
Figure~\ref{fig:cycle_validation} compares the \gaia DR4
magnetic-cycle periods with the corresponding literature values.
Using the same matching criterion adopted for the rotation-period
validation (Sect.~\ref{sec:lit_validation}), 28\%, 10\%, and 17\%
of the {\it Kepler}, ZTF, and ASAS-SN periods, respectively, agree
directly with the \gaia periods. When harmonic matches are also
considered, these fractions increase to 53\%, 41\%, and 48\%,
respectively. The accumulation
near 190\,d reflects the lower period limit of the \gaia
cycle search.

To assess the statistical significance of these agreements, we
performed a permutation test using 20\,000 random permutations
of the literature periods within each catalogue, while keeping
the \gaia periods fixed. For each permutation, we computed the
fraction of direct matches within the adopted 20\% tolerance.
The mean fractions expected from random associations are 28\%,
12\%, and 15\% for {\it Kepler}, ZTF, and ASAS-SN, respectively.
The corresponding one-sided permutation-test $p$-values,
calculated as the fractions of permutations yielding an agreement
at least as large as observed, are 0.574, 0.790, and 0.191.
Thus, none of the three comparisons shows a statistically
significant excess of matching periods over random associations.

The limited agreement should be interpreted in the context of
the different observables and methodologies used to identify
long-term variability. In particular,
\citet{2017A&A...603A..52R} derived activity-cycle periods
from variations in the amplitude of rotational modulation
measured in individual \textit{Kepler} quarters, rather than from
variations in the mean stellar brightness, as adopted in our
analysis. 
The ZTF and ASAS-SN catalogues, on the other hand, report
photometric periodicities that are not necessarily associated
with magnetic activity cycles.

Furthermore, the determination of long-term periodicities is
intrinsically challenging when the observing baseline covers
only a few cycles, particularly in the presence of irregular
sampling and evolving stellar activity. Different surveys can
therefore recover different characteristic timescales, potentially
associated with magnetic cycles or the long-term evolution of
active regions. Consequently, the lack of statistically
significant agreement does not necessarily imply that the
detected long-term variability is spurious, but highlights
the limitations of cross-survey comparisons for validating
individual magnetic-cycle periods.

\subsection{Validation of radial-velocity periods}

\begin{figure}
\centering
\includegraphics[width=\columnwidth]{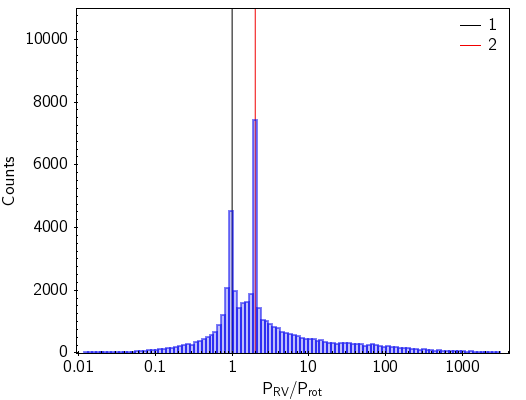}
\caption{
Distribution of the ratio between the radial-velocity period
($P_{\rm RV}$) and the photometric rotation period ($P_{\rm rot}$) for
sources with both measurements. The vertical  lines indicate period ratios of 1 and 2.
}
\label{fig:rvratio}
\end{figure}

As an internal consistency check, we compared the radial-velocity
periods with the photometric rotation periods for sources with both
measurements. Figure~\ref{fig:rvratio} shows the distribution of the
ratio $P_{\rm RV}/P_{\rm rot}$ for the published sample of
radial-velocity periods. The distribution exhibits two prominent
feature around $P_{\rm RV}/P_{\rm rot}\approx1$ and 2, demonstrating
that the recovered radial-velocity periods are not randomly distributed
with respect to the photometric rotation periods.

The peak at $P_{\rm RV}/P_{\rm rot}\approx1$ may have more than one
physical origin. In single magnetically active stars,  surface
features such as spots and faculae can induce radial-velocity variations modulated at the
stellar rotation period \citep{2011A&A...528A...4B}. A similar period
ratio is also expected for synchronised binary systems, where the
radial-velocity period traces the orbital motion while the photometric
modulation traces stellar rotation, with
$P_{\rm orb}\approx P_{\rm rot}$. The prominent feature around
$P_{\rm RV}/P_{\rm rot}\approx2$ may likewise have different origins.
In magnetically active stars, the photometric period can be detected at
half the actual rotation period when two similar active regions produce
two comparable modulations per rotation. In binary systems, a similar
ratio can arise when $P_{\rm RV}$ traces the orbital period while the
photometric variability exhibits two similar modulations per orbit, as
can occur for ellipsoidal variability or for two active longitudes
approximately $180$\,deg apart \citep{1985ApJ...295..143M}.
A detailed statistical characterisation and astrophysical interpretation
of the stellar populations contributing to these features, based on a
sample of approximately 50\,000 sources, are beyond the scope of the
present work and will be presented in a dedicated future study.

\subsection{Flare validation}
\label{sec:flare_validation}

We validated the \gaia DR4 flare catalogue by cross-matching it with
independent flare catalogues derived from the high-cadence photometry of
the TESS and K2 space missions and the ground-based ZTF survey.
For TESS, we used the flare catalogues published by
\citet{pietras} and \citet{seli}, while for K2 we employed
the catalogue of \citet{ilin2021}.
For ZTF, we used the M-dwarf flare catalogue of
\citet{2026MNRAS.546ag145L}.

A positional cross-match was first performed between the \gaia sources and
those contained in the external catalogues. Flare events were then matched
using their occurrence times. Given the sparse \gaia sampling, only a
limited number of simultaneous detections are expected even when the same
stars are observed by both surveys.

The comparison yielded 562 stars in common with the catalogue of
\citet{pietras} and 731 stars in common with the catalogue of
\citet{seli}. After accounting for overlaps between the two samples, a
total of 831 unique stars were found to be common between \gaia and the
TESS flare catalogues. Among these sources, six flare events were
independently detected by both \gaia and TESS. In addition, thirteen stars
were found in common with the K2 flare catalogue of \citet{ilin2021},
yielding two independently detected flare events.
The comparison with the ZTF catalogue of \citet{2026MNRAS.546ag145L}
yielded 14 stars in common, with no coincident flare detections.
The results are summarised in Table~\ref{tab:flare_validation_external}.

\begin{table}
\centering
\caption{Cross-match between the \gaia DR4 flare catalogue and external
flare catalogues.}
\label{tab:flare_validation_external}
\begin{tabular}{lcc}
\hline
\hline
Catalogue & Common stars & Common flares \\
\hline
\cite{pietras} & 562 & 6 \\
\cite{seli} & 731 & 5 \\
TESS (union) & 831 & 6 \\
\cite{ilin2021} & 13 & 2 \\
\cite{2026MNRAS.546ag145L} & 14 & 0 \\
\hline
\end{tabular}
\tablefoot{TESS (union) refers to the combined sample of the
\citet{pietras} and \citet{seli} catalogues, with duplicate
sources counted only once.}
\end{table}

\begin{figure*}
\centering
\includegraphics[width=0.48\textwidth]{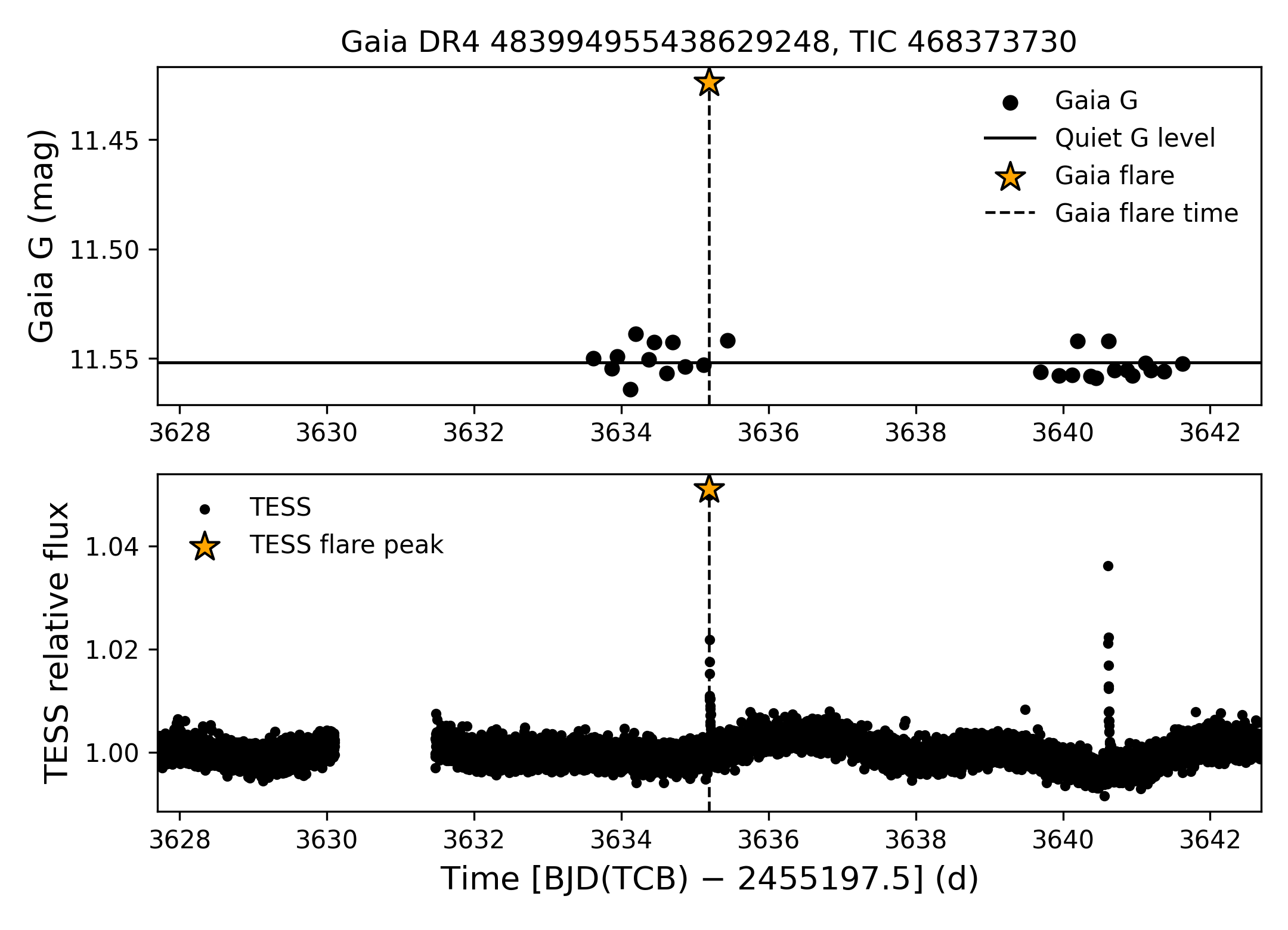}
\includegraphics[width=0.48\textwidth]{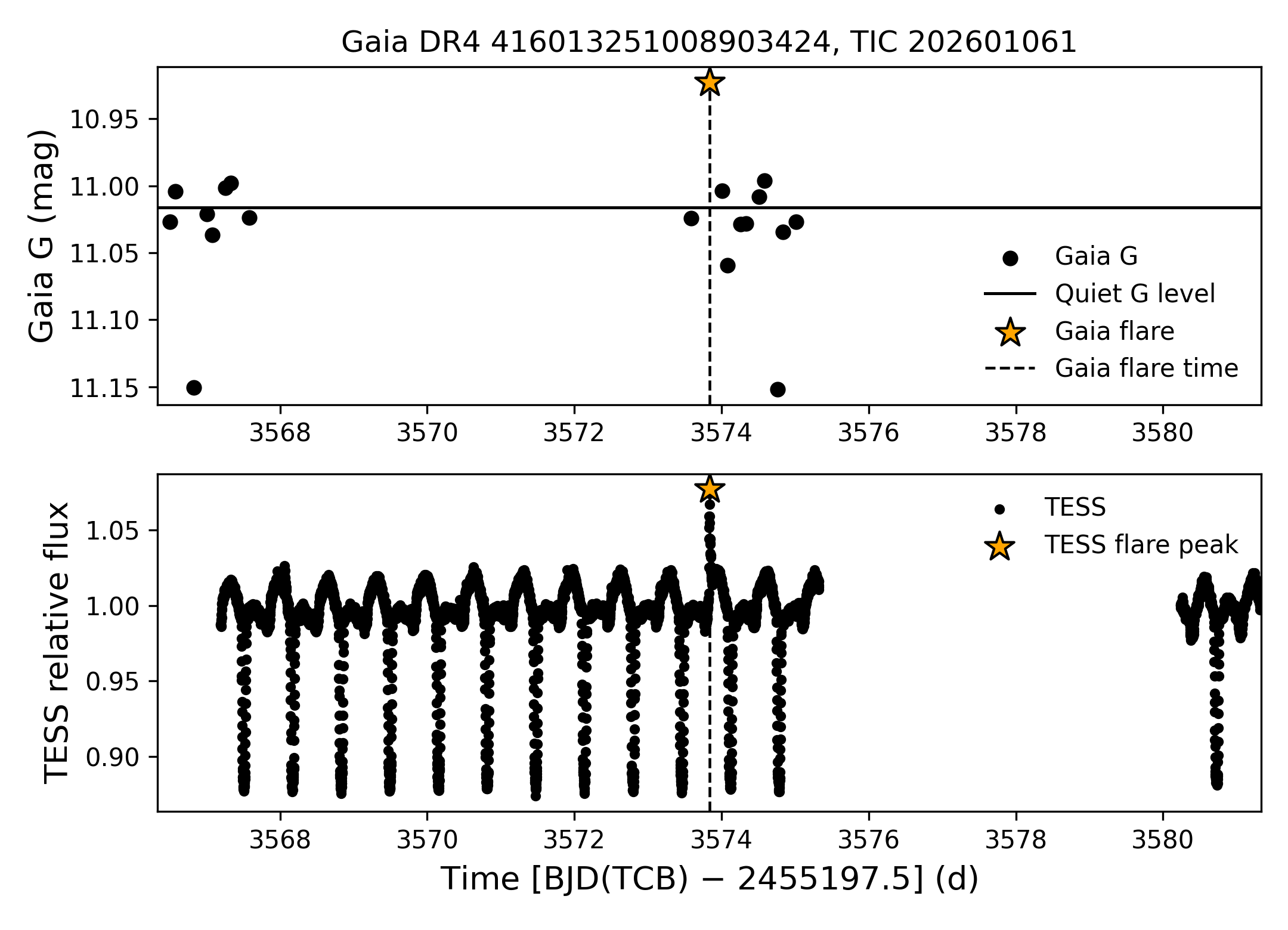}
\caption{
Examples of flare events independently detected by \gaia and TESS. \textit{Upper
panels}: \gaia epoch photometry around the flare event. \textit{Lower panels}: Corresponding TESS light curves. The vertical dashed
line marks the \gaia flare epoch, and the orange symbols indicate the flare
detections. For these sources, the flare amplitude is measured relative to
the mean quiescent magnitude of the \gaia segment
(\texttt{reference\_model = 1}).
}
\label{fig:tess_flare_validation}
\end{figure*}

\begin{figure*}
\centering
\includegraphics[width=0.48\textwidth]{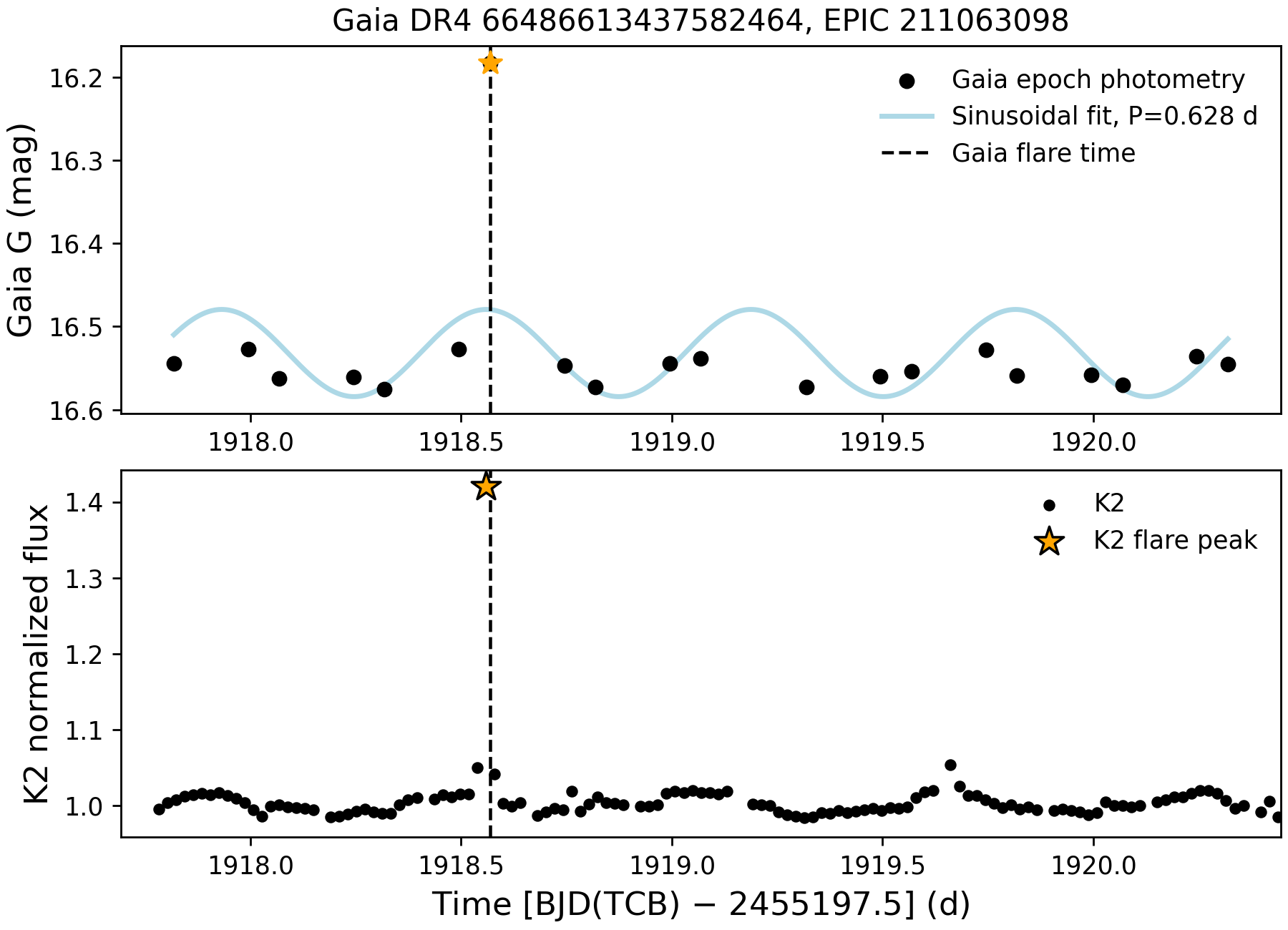}
\includegraphics[width=0.48\textwidth]{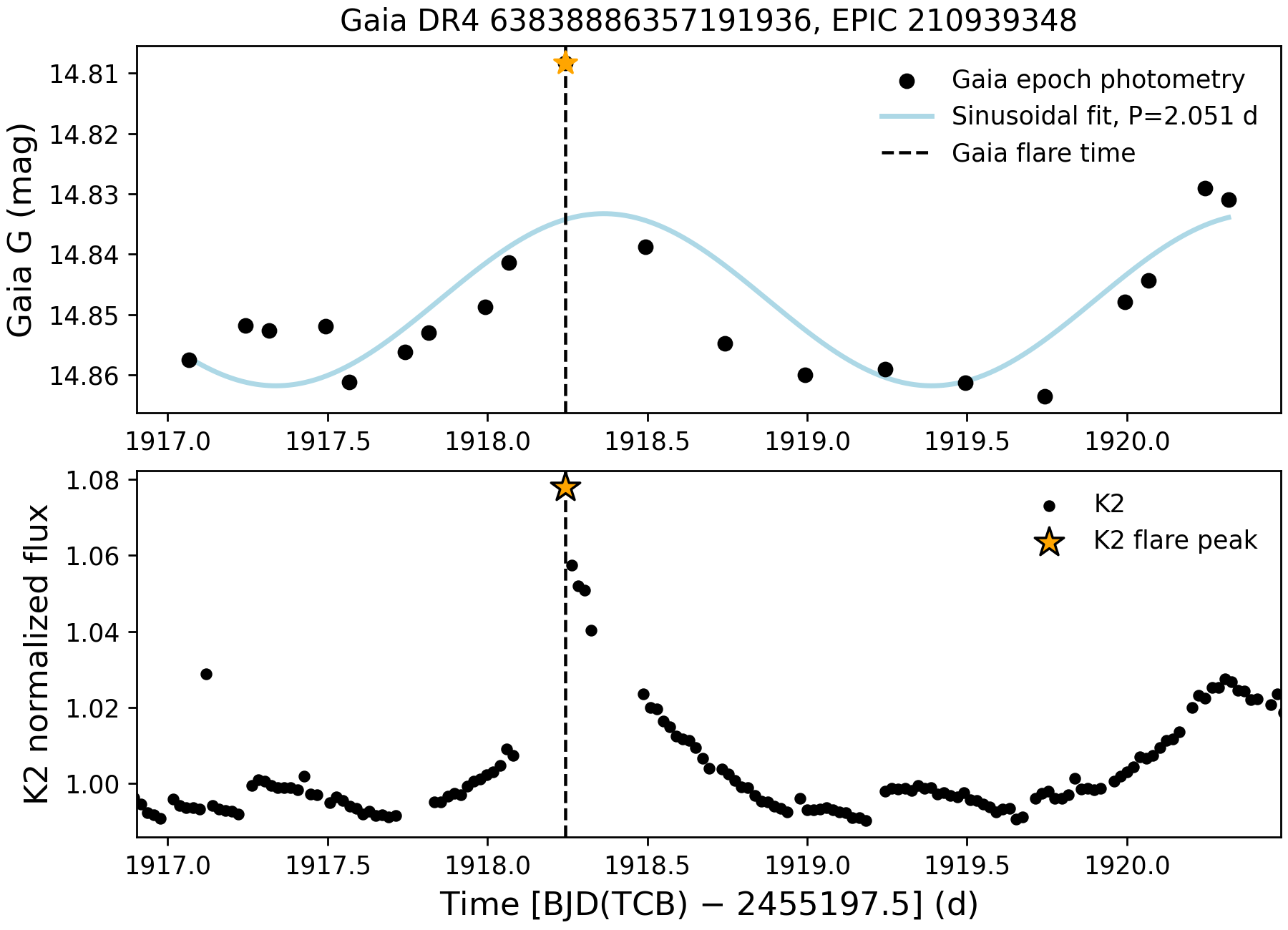}
\caption{
Examples of flare events independently detected by \gaia and K2. \textit{Upper
panels}: \gaia epoch photometry around the flare event together with
the sinusoidal model used as the quiescent reference. \textit{Lower
panels}: Corresponding K2 light curves. The vertical dashed line
marks the \gaia flare epoch, and the orange symbols indicate the flare
detections. For these sources, the flare amplitude is measured relative to
the sinusoidal model (\texttt{reference\_model = 0}).
}
\label{fig:k2_flare_validation}
\end{figure*}

The comparison therefore identified eight flare events independently
detected by \gaia and by external high-cadence surveys, providing an
independent validation of the \gaia flare detection pipeline.
Representative examples are shown in
Figs.~\ref{fig:tess_flare_validation} and
\ref{fig:k2_flare_validation}, which compare the \gaia epoch photometry
with the corresponding observations from the external surveys.

The high-cadence light curves also illustrate the limitations imposed by
the sparse \gaia sampling. In particular, additional flare events visible
in the TESS light curve of Gaia DR4 416013251008903424
(TIC 202601061) occur at epochs not sampled by \gaia and therefore cannot
be recovered from the \gaia observations.

We did not attempt a quantitative comparison of the flare amplitudes
measured by \gaia and by TESS or K2. In addition to the different instrumental
passbands, the high-cadence observations can resolve the flare evolution
and its peak, whereas \gaia can sample the event at a different phase.
The \gaia amplitude therefore does not necessarily correspond to the peak
flare amplitude measured by TESS or K2.

The examples also illustrate the two quiescent-state models adopted by
the \gaia flare detection pipeline. For the \gaia--TESS matches, the flare
amplitude is measured relative to the mean quiescent magnitude of the
segment (\texttt{reference\_model = 1}), whereas for the \gaia--K2
matches it is measured relative to the sinusoidal model describing the
rotational modulation (\texttt{reference\_model = 0}). The second \gaia--TESS example shown in
Fig.~\ref{fig:tess_flare_validation} corresponds to an eclipsing binary,
illustrating that the \gaia pipeline can recover a flare event in the
presence of eclipse-induced photometric variability.

\section{Results and discussion}

The \gaia DR4 catalogue of magnetic variables provides an unprecedented
view of stellar magnetic activity across a wide range of stellar masses
and evolutionary stages. In the following sections we first revisit the
period--amplitude diagram using the greatly expanded DR4 sample and
investigate its relation with the colour--brightness correlation. We then
analyse the stellar populations occupying different regions of the
diagram, explore the population of `blueing variables', and present
representative examples that demonstrate the scientific potential of the
catalogue.


\subsection{The period--amplitude diagram and colour--brightness correlations}
\label{sec:padiagram}

To investigate the morphology of the period--amplitude ($P$--$A$ ) diagram, we
constructed a homogeneous high-quality reference sample containing
approximately 1.2 million rotational-modulation variables. The sample was
restricted to Gold and Silver quality sources with mean magnitudes in the
range $13.3\,\mathrm{mag}<G<15.5\,\mathrm{mag}$ to limit magnitude-dependent selection effects on the observed amplitude
distribution (Fig.~\ref{fig:amplitude_sensitivity}). To further reduce
contamination from eclipsing binaries, we retained only sources satisfying
$\mathrm{Abbe}<0.74$ and $\chi_{\rm min}<5.37$. The Abbe index measures
the degree of correlation between consecutive observations in a time
series. These light-curve diagnostics and their use for discriminating
between rotational-modulation variables and eclipsing binaries are
discussed in detail in Appendix~\ref{sec:diagnostics}.

Following \citet{2023A&A...674A..20D}, we also rejected sources with
$|\mathrm{corr}_{\mathrm{ipd}}|>0.7$ or
$|\mathrm{corr}_{\mathrm{exf}}|>0.7$, where
$\mathrm{corr}_{\mathrm{exf}}$ denotes the correlation of the
$G$-band photometry with the BP/RP flux excess factor and corresponds
to the \texttt{phot\_g\_corr\_exf} column of the
\texttt{gaiadr4.spurious\_signals} table.
A detailed discussion of both indicators is provided by
\citet{2023A&A...674A..25H}.
This additional filtering reduces contamination from spurious
rotational periods associated with instrumental systematics.

\begin{figure*}
\centering
\begin{subfigure}{0.48\textwidth}
    \includegraphics[width=\linewidth]{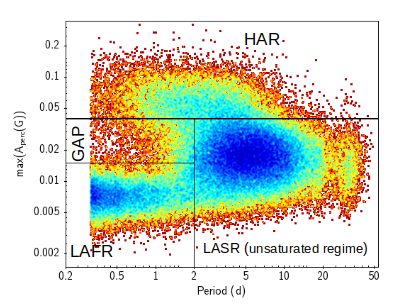}
    \caption{}
\end{subfigure}
\hfill
\begin{subfigure}{0.48\textwidth}
    \includegraphics[width=\linewidth]{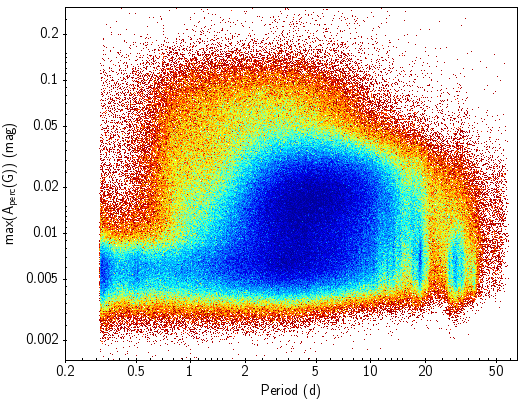}
    \caption{}
\end{subfigure}
\caption{
Comparison of the period--amplitude diagrams obtained from homogeneous
high-quality samples of rotational-modulation variables in \gaia DR3 (\textit{left})
and \gaia DR4 (\textit{right}). The empirical LAFR, LASR, and HAR regions defined
for \gaia DR3 are indicated in the left panel.
}
\label{fig:pa_dr3_dr4}
\end{figure*}

Figure~\ref{fig:pa_dr3_dr4} compares the $P$--$A$   diagrams obtained from
homogeneous samples in \gaia DR3 and \gaia DR4. The empirical subdivision
of the DR3 diagram into the low-amplitude fast rotator (LAFR), low-amplitude slow rotator (LASR), and high-amplitude rotator (HAR) regions
provided a useful description of the available data. The much larger
\gaia DR4 sample, however, reveals that these regions are connected by a
nearly continuous distribution, with stars progressively populating the
intermediate areas that appeared sparsely populated in DR3. This indicates
that the apparent separation between the three regions in the DR3 diagram
largely reflected the more limited observational sample available at that
time.

The increase in the number of detected sources is particularly pronounced
at low modulation amplitudes, making the HAR region appear less prominent
than in \gaia DR3. This behaviour is consistent with the improved
completeness of the \gaia DR4 catalogue, resulting from both the longer
observational baseline and the refinements introduced in the rotational
modulation pipeline (Sect.~\ref{sec:method}). Interestingly, despite the
much larger sample size, a relative dearth of stars around rotation
periods of $\sim20$\,d remains visible in the diagram. Whether this feature
reflects residual observational biases or an intrinsic property of the
underlying stellar population remains an open question.

\begin{figure*}
\centering
\begin{subfigure}{0.48\textwidth}
    \includegraphics[width=\linewidth]{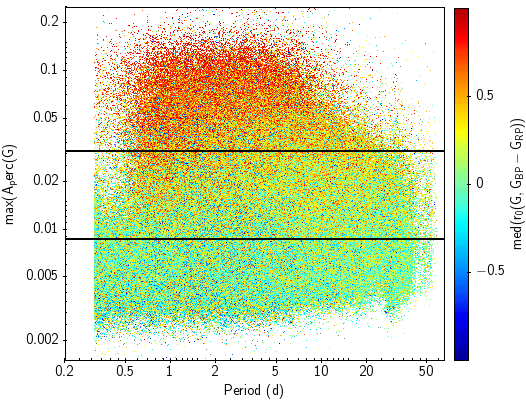}
\end{subfigure}
\hfill
\begin{subfigure}{0.48\textwidth}
    \includegraphics[width=\linewidth]{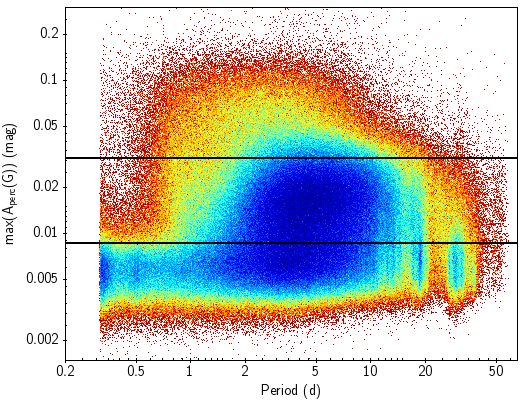}
\end{subfigure}
\caption{
\textit{Left}: \gaia DR4 period--amplitude diagram colour-coded according to the
median Pearson correlation coefficient between the \gaia $G$ magnitude and
the $G_{\rm BP}-G_{\rm RP}$ colour. \textit{Right}: Density map of the same
sample. In both panels, the horizontal dashed lines mark the two
transition amplitudes ($A_1=0.0087$\,mag and $A_2=0.031$\,mag) inferred
from the piecewise-linear modelling of the median colour--brightness
correlation.
}
\label{fig:pa_corr}
\end{figure*}

Although the density distribution appears nearly continuous, a remarkable
internal organisation emerges when the $P$--$A$  diagram is colour-coded
according to the median Pearson correlation coefficient between the
$G$-band magnitude and the $G_{\rm BP}-G_{\rm RP}$ colour
(Fig.~\ref{fig:pa_corr}). Rather than varying randomly across the diagram,
the median colour--brightness correlation changes smoothly with modulation
amplitude. High-amplitude variables are predominantly characterised by
strong positive correlations, whereas the lowest-amplitude stars exhibit
weak or nearly absent correlations. Between these two extremes, the median
correlation increases progressively with the modulation amplitude,
suggesting the presence of characteristic transition amplitudes separating
different regimes of magnetic variability.

To quantify this behaviour, we modelled the dependence of the median
colour--brightness correlation coefficient on the modulation amplitude
using continuous piecewise-linear regressions. Model comparison based on
the Bayesian information criterion strongly favours a model with two
transition amplitudes over models with zero or one transition. The
robustness of the solution was verified by repeating the analysis over a
broad range of logarithmic binnings, minimum numbers of sources per bin,
weighting schemes, and summary statistics, while restricting the fit to
the central 98\% of the amplitude distribution. The preferred model
consistently identifies two transition amplitudes located at
$A_1=0.0087$\,mag and $A_2=0.031$\,mag.

As shown in Fig.~\ref{fig:pa_corr}, these transition amplitudes naturally
partition the continuous $P$--$A$  diagram into three amplitude regimes. The upper
transition lies close to the empirical boundary separating the former LASR
and HAR regions identified in \gaia DR3, whereas the lower transition
indicates that the former LAFR does not represent an isolated population,
but rather the low-amplitude extension of a broader regime that also
includes the lower-amplitude part of the former LASR. The \gaia DR4 data
therefore suggest that the $P$--$A$  diagram is more naturally interpreted as a
continuous distribution structured by two characteristic transition
amplitudes than as three discrete stellar populations.

The smooth variation of the median colour--brightness correlation across the diagram indicates that these transitions are accompanied by gradual changes in the dominant photospheric contributors to the observed variability. Following the interpretation proposed by \citet{2008A&A...480..495M}, stars exhibiting the strongest positive colour--brightness correlations are generally associated with spot-dominated variability, whereas progressively weaker correlations are consistent with an increasing contribution from bright faculae.

\begin{figure}
\centering
\includegraphics[width=\columnwidth]{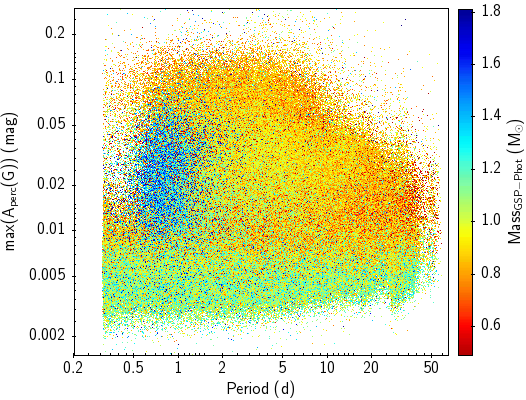}
\caption{
\gaia DR4 period--amplitude diagram colour-coded by the stellar masses
estimated by the \texttt{GSP-Phot} module.
}
\label{fig:pa_mass}
\end{figure}

Additional insight is provided by the stellar masses estimated by the
\gaia\ DR4 General Stellar Parametrizer from Photometry (\texttt{GSP-Phot}) pipeline \citep{2023A&A...674A..27A}.
The low-amplitude regime is preferentially populated by stars with
masses around $1.1$--$1.2\,M_\odot$(Fig.~\ref{fig:pa_mass}). Above the first transition amplitude, lower-mass stars ($\sim0.5$--$1.0\,M_\odot$) become increasingly prominent and populate both the intermediate- and high-amplitude regimes. Within this population, the lowest-mass sources, with masses close to
$0.5\,M_\odot$, tend to trace the upper-amplitude envelope of the
distribution, particularly at intermediate and long rotation periods.
A distinct feature is instead observed at short periods
($P\lesssim2$--3\,d), where a well-defined sequence of stars with masses
around $1.3$--$1.4\,M_\odot$ extends from the intermediate- into the
lower part of the high-amplitude regime. This sequence is consistent
with the expected location of the Kraft break and largely fills the
region that appeared sparsely populated in the \gaia DR3 diagram.

Overall, the \gaia DR4 data indicate that the $P$--$A$  diagram is best described
as a continuous distribution structured by two characteristic transition
amplitudes. These amplitude regimes are clearly reflected in the
colour--brightness correlations and are accompanied by systematic changes
in the stellar-mass distribution. In particular, the low-amplitude regime
is dominated by stars with masses around $1.1$--$1.2\,M_\odot$, whereas
the intermediate- and high-amplitude regimes span a broader range of
stellar masses. Together, these results suggest that the identified
transition amplitudes define distinct observational regimes of stellar
magnetic variability. Their physical origin and implications for stellar
magnetic activity will be investigated in a dedicated future study.

\subsection{Blueing variables}
\label{sec:significant_corr}

The analysis of the  $P$--$A$ diagram presented in Sect.~\ref{sec:padiagram}
included all measured colour--brightness correlation coefficients,
irrespective of their statistical significance. This choice preserves
stars with weak or undetected colour variations and is therefore
appropriate for characterising the overall morphology of the sample. We
 restricted the analysis to segments in which the correlation between
$G$ and $G_{\rm BP}-G_{\rm RP}$ was statistically significant ($p<0.1$).
For each source, we computed the median correlation coefficient,
$\mathrm{med}[r_0(G,G_{\rm BP}-G_{\rm RP})]$, using only the significant
segments.

\begin{figure}
\centering
\includegraphics[width=\columnwidth]{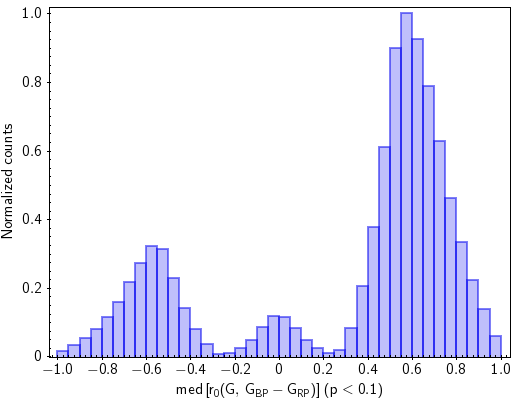}
\caption{
Distribution of the median colour--brightness correlation coefficient,
$\mathrm{med}[r_0(G,G_{\rm BP}-G_{\rm RP})]$, computed for each source
using only segments with statistically significant correlations
($p<0.1$). Positive and negative values correspond to stars becoming
redder and bluer as they become fainter, respectively.
}
\label{fig:r0_significant}
\end{figure}

Figure~\ref{fig:r0_significant} shows the resulting distribution. The
dominant positive component corresponds to reddening variables, that is,
sources that become redder as they become fainter. As discussed in the
previous section, strong positive colour--brightness correlations are
generally interpreted as signatures of spot-dominated variability,
whereas weak or nearly null correlations are thought to reflect an
increasing contribution from bright faculae
\citep{2008A&A...480..495M}. The distribution also displays a distinct
negative component, centred approximately around $r_0\approx-0.5$,
corresponding to sources that become bluer as they become fainter.

Blueing behaviour has previously been reported by
\citet{2008A&A...480..495M} in magnetically active close binary systems
and by \citet{2019ApJ...879..114I} in the OGLE survey. The \gaia DR3
analysis showed that this phenomenon is also present in a much larger
population of stars and that the explanations proposed in the
literature could account for only a minority of the observed sources
\citep{2023A&A...674A..20D}. The \gaia DR4 catalogue confirms the
presence of a substantial population of blueing variables.

Among sources with statistically significant colour--brightness
correlations, approximately 15\% have
$\mathrm{med}[r_0(G,G_{\rm BP}-G_{\rm RP})]<-0.3$, while about 12\% and
3\% have values below $-0.5$ and $-0.7$, respectively. The physical
origin of the majority of these objects therefore remains uncertain.
Their large number in the \gaia DR4 catalogue provides an unprecedented
observational sample for future investigations of the mechanisms
responsible for this peculiar colour behaviour.

\subsection{Rotation and magnetic activity in open clusters}
\label{sec:open_clusters}

Open clusters provide natural laboratories for investigating the
evolution of stellar rotation and magnetic activity. Since the members
of an individual cluster form an approximately coeval population, the
comparison of clusters of different ages allows this evolution to be
traced over time. Open clusters have therefore long been used to
constrain the rotational evolution of late-type stars and its connection
with magnetic activity
\citep[e.g.][]{2007MNRAS.377..741I,2010A&A...520A..15M}. The advent of
\gaia has greatly expanded this field by providing homogeneous astrometry,
photometry, and stellar parameters for large samples of cluster members.
Recent studies have demonstrated the potential of \gaia data for
investigating stellar rotation and activity in open clusters spanning a
wide range of ages
\citep{2025A&A...700L..13A,2025A&A...702A.218F,2026A&A...711A..67P}.
In particular, the empirical relation between rotation period, stellar
mass, and age established from coeval populations provides the basis of
gyrochronology \citep{2003ApJ...586..464B}.

To illustrate the potential of the \gaia DR4 magnetic-variability
catalogue for open-cluster studies, we cross-matched the
rotational-modulation catalogue with the homogeneous open-cluster
compilation of \citet{2024A&A...686A..42H}, identifying 101\,043
rotational variables associated with open clusters. From this
cross-match, we selected a homogeneous subsample by applying the criteria
defined in Sect.~\ref{sec:padiagram}, ensuring approximately uniform
sensitivity to photometric modulation amplitudes and low contamination
from eclipsing binaries. We further restricted the sample to stars with
\texttt{GSP-Phot} masses in the range $0.9<M/M_\odot<1.1$, thereby reducing the
dependence on stellar mass. The sources were grouped into logarithmic age
bins using the cluster ages reported by
\citet{2024A&A...686A..42H}.

\begin{figure*}
\centering
\includegraphics[width=\textwidth]{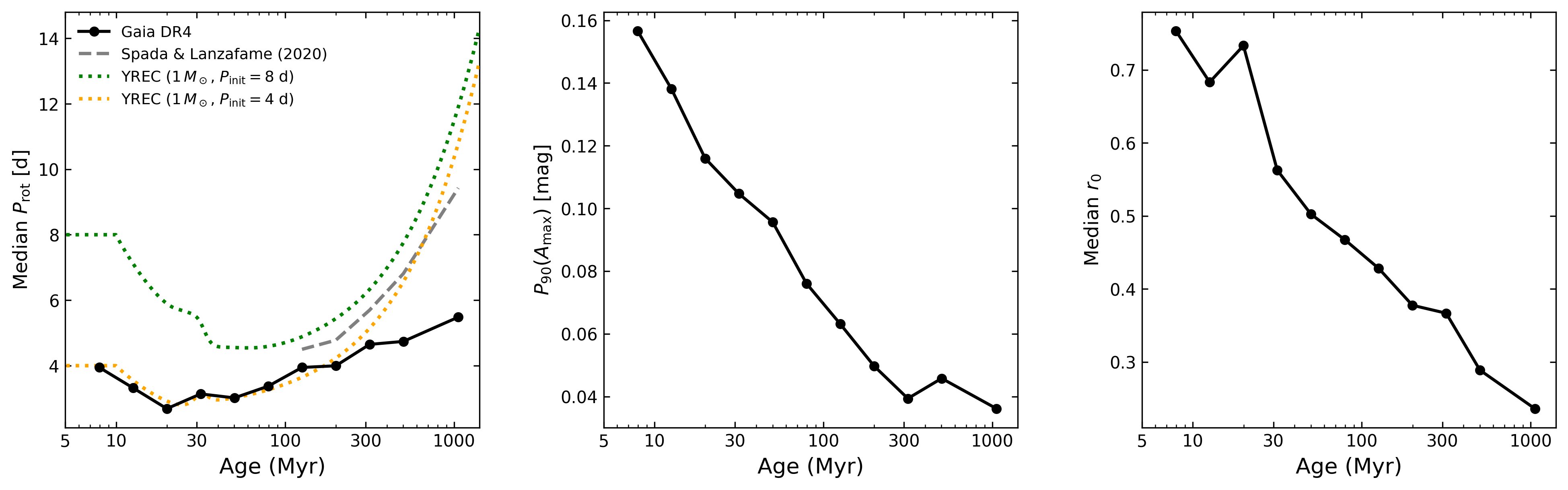}
\caption{
Evolution of rotation and magnetic-activity diagnostics for
open-cluster members selected using the homogeneous-sample criteria
of Sect.~\ref{sec:padiagram} and restricted to \texttt{GSP-Phot} masses
$0.9<M/M_\odot<1.1$. Cluster ages are from
\citet{2024A&A...686A..42H}.
Left: Median \gaia DR4 rotation period as a function of cluster age,
compared with the slow-rotator sequence predicted by the two-zone
rotational-evolution model of \citet{2020A&A...636A..76S} and with
YREC evolutionary tracks \citep{2026ApJ..1006..220P} for a
$1\,M_\odot$ star with initial rotation periods of 4 and 8\,d.
Middle: 90th percentile of the maximum photometric activity
amplitude.
Right: Median Pearson correlation coefficient between the \gaia
$G$ magnitude and $G_{\rm BP}-G_{\rm RP}$ colour.
}
\label{fig:open_clusters}
\end{figure*}

Figure~\ref{fig:open_clusters} shows the evolution of three diagnostics
within these age bins. The median rotation period characterises the
typical rotational behaviour of the population, while the 90th
percentile of the maximum photometric activity amplitude traces the
upper envelope of the photometric variability. For the
colour--brightness correlation, we used the median to characterise the
typical behaviour of the population.

For comparison with the observed rotation periods, the left panel also
includes the slow-rotator sequence predicted by the two-zone
rotational-evolution model of \citet{2020A&A...636A..76S}. The model
rotation period was interpolated at the mass and cluster age of each
individual star, and the median of these predicted periods was calculated
in each age bin using the same stars and the same statistic as for the
\gaia rotation periods. The panel also shows two Yale rotating evolution code (YREC) evolutionary tracks
\citep[][]{2026ApJ..1006..220P} for a $1\,M_\odot$ star, computed with
initial rotation periods of 4 and 8\,d.

The median rotation period (left panel) initially decreases from about
4\,d in the youngest populations to approximately 3\,d and subsequently
increases, reaching about 5.5\,d at $\sim1$\,Gyr. This evolution
qualitatively resembles that expected for solar-mass stars, with an
initial spin-up during pre-main-sequence contraction followed by
rotational spin-down due to angular-momentum loss through magnetised
stellar winds. At young ages, the \gaia medians lie close to the 4-d YREC
track and show a similar initial decrease followed by an increase in
rotation period. At later ages, however, the \gaia sequence increases
more slowly than predicted by the rotational-evolution models and
progressively departs from both the YREC tracks and the
\citet{2020A&A...636A..76S} sequence.

This increasing discrepancy is consistent with the \gaia period-selection
effects discussed in Sect.~\ref{sec:detection_efficiency}. Simulations by
\citet{2012MNRAS.421.2774D} showed that the rotation-period recovery
efficiency decreases towards longer periods. As stellar populations age
and progressively spin down, \gaia therefore preferentially recovers the
faster-rotating part of the population, shifting the observed median
towards shorter periods. This selection effect provides a natural
explanation for the increasing departure of the \gaia medians from both
the \citet{2020A&A...636A..76S} sequence and the YREC tracks at older
ages. Conversely, the close agreement with the 4 d YREC track at young
ages should not be interpreted as favouring this initial rotation period
over the 8 d case.

The middle panel of Fig.~\ref{fig:open_clusters} reveals a pronounced
decline in the upper envelope of photometric activity with age. The
90th percentile of the maximum photometric activity amplitude decreases
from approximately 0.16\,mag in the youngest populations to about
0.04\,mag at $\sim1$\,Gyr, showing that strongly modulated stars become
progressively less variable as the population ages.

The colour--brightness behaviour also changes systematically with age
(right panel). The median correlation coefficient between the \gaia $G$
magnitude and $G_{\rm BP}-G_{\rm RP}$ colour decreases from
$r_0\approx0.7$--0.8 in the youngest populations to approximately 0.25
at $\sim1$\,Gyr. As discussed in Sect.~\ref{sec:padiagram}, strong
positive colour--brightness correlations are characteristic of
variability dominated by cool starspots, whereas weaker correlations may
indicate an increasing relative contribution from bright magnetic
structures such as faculae \citep{2008A&A...480..495M}. The simultaneous
decline of photometric amplitude and colour--brightness correlation
therefore suggests that the evolution of magnetic variability involves
both a reduction in its strength and a change in the relative
contribution of the surface structures responsible for the observed
modulation.

These results illustrate how different \gaia magnetic-activity diagnostics
can be used to trace changes in stellar rotation and magnetic variability
with age. The \gaia period-selection function must, however, be taken into
account when interpreting the rotational evolution, particularly at longer
periods. Future long-baseline photometric surveys such as PLATO, for which
simulations predict an improved recovery of slow rotators with increasing
observing baseline \citep{2024A&A...689A.229B}, will provide complementary
constraints on this regime.

\subsection{\textit{Kepler} targets}
\label{sec:kepler_targets}

We cross-matched the \gaia DR4 magnetic-variability catalogue with the
\textit{Kepler} catalogues of \citet{santos2019,santos2021}, identifying
148\,891 stars previously observed by the \textit{Kepler} mission.
The \gaia and \textit{Kepler} photometric time series provide
complementary information on stellar magnetic variability.
\textit{Kepler} provides nearly continuous, high-precision photometry,
which is particularly well suited to measuring rotational variability.
However, its observations are divided into $\sim$90-day quarters, and
combining different quarters into a homogeneous long-term light curve
requires correcting for instrumental offsets and discontinuities between
them. \gaia, in contrast, provides photometric measurements within a
common photometric system over a longer temporal baseline, making it
particularly valuable for searching for long-term magnetic variability.

Within the cross-matched sample, the \gaia DR4 processing detected
15,142 rotation periods and 2,024 candidate magnetic cycles. Of the
2,024 cycle candidates, 189 are associated with stars for which a
photometric activity cycle was previously reported by
\citet{2017A&A...603A..52R}, as discussed in
Sect.~\ref{sec:cycle_validation}. The remaining 1,835 are not included
in their cycle catalogue and therefore substantially extend the sample
of candidate magnetic cycles identified among \textit{Kepler} targets.
One example is shown in the bottom panel of
Fig.~\ref{fig:cyclesnoper}.

\begin{figure*}
\centering
\includegraphics[width=0.48\textwidth]{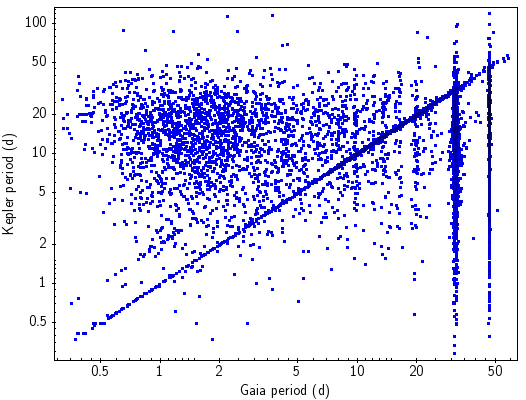}
\hfill
\includegraphics[width=0.48\textwidth]{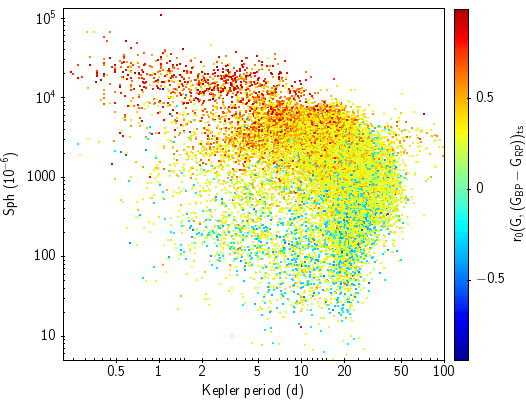}
\caption{
\gaia and \textit{Kepler} diagnostics for the cross-matched sample.
\textit{Left:} Comparison of the rotation periods measured by \gaia
DR4 and those derived from \textit{Kepler} photometry by
\citet{santos2019,santos2021}. 
\textit{Right:} \textit{Kepler} photometric activity index ($S_{\rm ph}$)
from \citet{santos2019,santos2021} as a function of the \textit{Kepler}
rotation period,  colour-coded
according to the global \gaia colour--brightness correlation coefficient
$r_{0,\mathrm{ts}}$.
}
\label{fig:kepler}
\end{figure*}

A direct comparison of the \gaia and \textit{Kepler} rotation periods
is shown in the left panel of Fig.~\ref{fig:kepler}. Among the
15,142 \textit{Kepler} targets for which a rotation period was recovered
by \gaia, 8,185 also have a rotation period reported by
\citet{santos2019,santos2021}, while no \textit{Kepler} rotation period
is available for the remaining 6,957 sources. Most of the \gaia periods
among the 8,185 sources with measurements from both datasets belong to
the Bronze class. The comparison shows a well-defined one-to-one
sequence together with a substantial population of discrepant periods,
consistent with the lower external agreement found for the Bronze sample
in Sect.~\ref{sec:lit_validation}.

The simultaneous multi-band \gaia observations provide additional
information that is not available from the monochromatic
\textit{Kepler} photometry. In particular, the \gaia DR4 catalogue reports
the global Pearson correlation coefficient $r_{0,\mathrm{ts}}$ between $G$
magnitude and $G_{\rm BP}-G_{\rm RP}$ colour, computed over the
complete \gaia time series. For many of the 148,891 cross-matched
\textit{Kepler} targets, the \gaia sampling does not allow the extraction
of a valid 140\,d segment and segment-based \gaia activity indicators
are therefore not available. We thus used the \textit{Kepler}
$S_{\rm ph}$ index as the photometric activity measure and combined it
with the global \gaia colour--brightness correlation.

The right panel of Fig.~\ref{fig:kepler} shows the
\textit{Kepler} $S_{\rm ph}$ index from
\citet{santos2019,santos2021} as a function of the \textit{Kepler}
rotation period, colour-coded according to the \gaia $r_{0,\mathrm{ts}}$
coefficient. No selection on the statistical significance of
$r_{0,\mathrm{ts}}$ was applied, so weak or negligible
colour--brightness correlations are also represented. Stars with larger
$S_{\rm ph}$ predominantly show strong positive colour--brightness
correlations, whereas stars with lower photometric variability generally
show weaker correlations and span a broader range of $r_{0,\mathrm{ts}}$,
including negative values.

As discussed in Sect.~\ref{sec:padiagram}, following the interpretation
of \citet{2008A&A...480..495M}, strong positive colour--brightness
correlations are generally associated with spot-dominated variability,
whereas progressively weaker correlations are consistent with an
increasing contribution from bright faculae. The behaviour visible in
Fig.~\ref{fig:kepler}, with the largest $S_{\rm ph}$ values
predominantly associated with strong positive $r_{0,\mathrm{ts}}$, is therefore
consistent with a larger contribution from spots in the most
photometrically active stars.

This interpretation can be placed in the context of previous studies of
spot and facular contributions to stellar variability.
\citet{reinhold2019} found a transition from spot-dominated variability
in more active stars to faculae-dominated variability in less active
stars. More recently, \citet{herbst2025} used an independent approach
to distinguish between these regimes in Sun-like \textit{Kepler} stars,
emphasising the importance of accounting for both spot and facular
contributions when comparing their variability with that of the Sun.
They found that 44 of the 48 stars in their analysed sample were
spot-dominated, while the remaining four occupied a transitional regime.
The \gaia colour--brightness correlations therefore provide a
complementary diagnostic for investigating the relative contributions of
spots and faculae across the much larger \textit{Kepler} sample.

\subsection{Magnetic cycles and flares}

The \gaia DR4 magnetic-variability catalogue contains
3\,118\,934 candidate magnetic cycles. Among these,
2\,050\,121 stars also have measured rotation periods, providing a
large homogeneous sample for investigating the relation between stellar
rotation and long-term magnetic variability across a broad range of
stellar properties.

The catalogue also contains 89\,355 stars with detected flare activity.
The statistical properties of stellar flares in \gaia data were recently
investigated by \citet{Distefano2026flare} using the DR3 flare sample.
The substantially larger DR4 sample will enable these analyses to be
extended to a much larger number of stars, providing improved statistics
for studies of stellar flare activity.

\subsection{M dwarfs and exoplanet studies}

M dwarfs constitute one of the largest and scientifically most valuable
populations represented in the \gaia DR4 magnetic-variability catalogue.
Adopting the \texttt{GSP-Phot} masses, we identified 2\,603\,513 stars with
measured rotation periods and masses below $0.6\,M_\odot$, which we used
as an approximate upper limit for the M-dwarf regime
\citep{Benedict2016,Schweitzer2019}. Among these, 364\,670 exhibit
candidate magnetic cycles, including 234\,116 for which both the
rotation and cycle periods are available, while 4416 show detected
flare activity. Furthermore, 422\,448 stars have masses below
$0.35\,M_\odot$, approximately corresponding to the fully convective
regime. This large and homogeneous sample provides an ideal laboratory
for investigating how stellar magnetic activity changes across the
transition between partially and fully convective stars.

M dwarfs are also prime targets for the detection and characterisation
of terrestrial exoplanets owing to their small radii and low masses. At
the same time, stellar magnetic activity represents one of the dominant
sources of astrophysical noise affecting both radial-velocity and
transit measurements, while also shaping the radiation environment
experienced by orbiting planets. The homogeneous measurements of stellar
rotation, candidate magnetic cycles, and flare activity provided by the
\gaia DR4 magnetic-variability catalogue therefore represent a valuable
resource for exoplanet studies.

To illustrate the potential of the catalogue for studies of nearby
low-mass stars and planetary systems, we cross-matched it with the \gaia
Catalogue of Nearby Stars \citep{2021A&A...649A...6G} and with the
confirmed exoplanet hosts listed in the NASA Exoplanet Archive
\citep{2025PSJ.....6..186C}. The results of both cross-matches are
summarised in Table~\ref{tab:exo}. More than $10^5$ nearby stars are
represented in the \gaia DR4 magnetic-variability catalogue, nearly
70\% of which are M dwarfs, providing a large sample of nearby active
low-mass stars suitable for detailed photometric, spectroscopic, and
radial-velocity follow-up observations. The cross-match with the
catalogue of confirmed exoplanet hosts identified 2391 systems with
measured rotation periods, including 91 M-dwarf hosts, showing that
\gaia DR4 provides magnetic-activity information for a substantial
sample of known planetary systems.

\begin{figure}[!htb]
\centering
\includegraphics[width=\columnwidth]{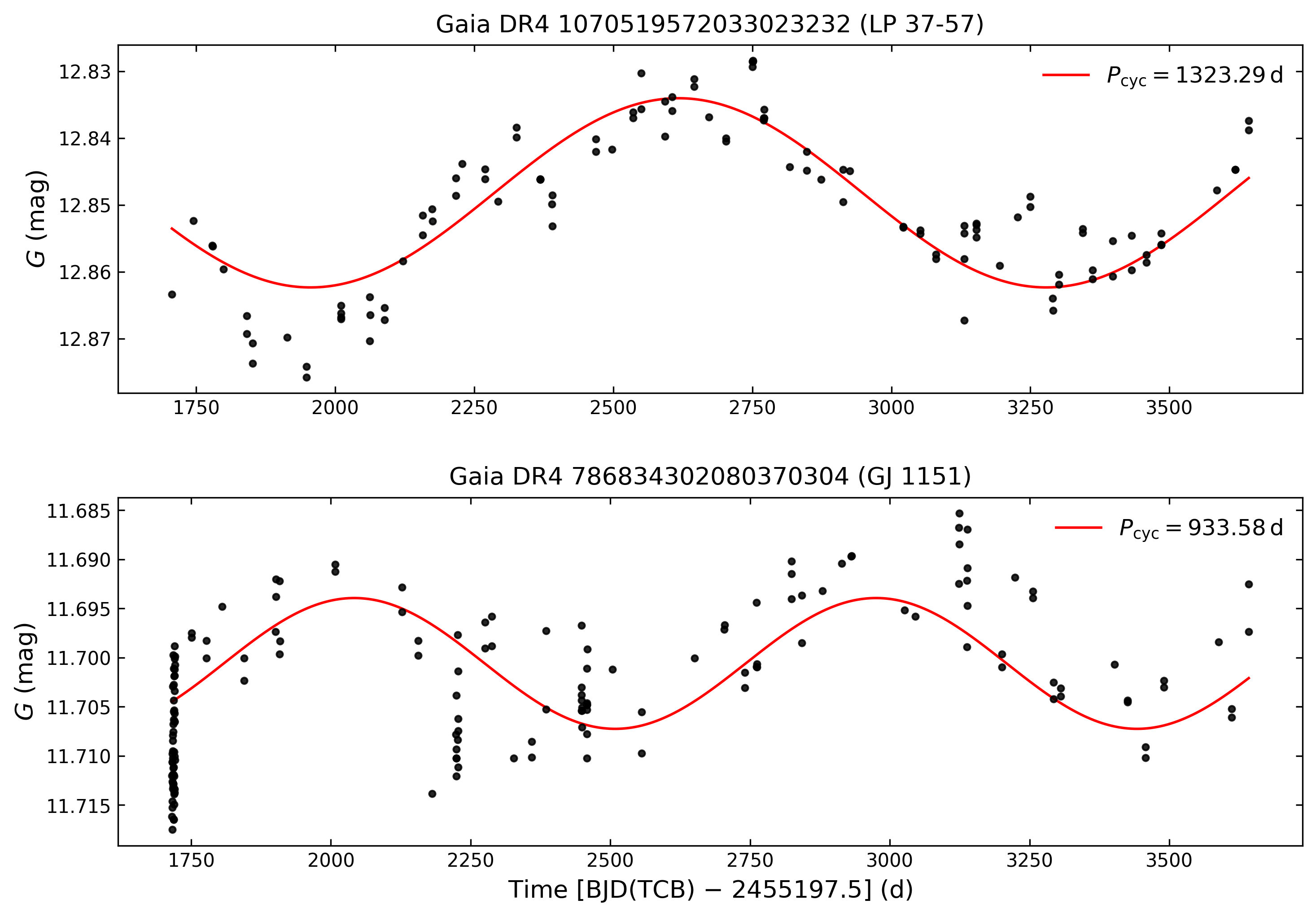}
\caption{
Examples of candidate magnetic cycles detected in nearby M dwarfs
contained in the \gaia DR4 magnetic-variability catalogue.
\textit{Top:} \gaia $G$-band time series of the confirmed exoplanet host
GJ~1151, showing long-term variability consistent with a candidate
magnetic cycle.
\textit{Bottom:} \gaia $G$-band time series of LP~37-57, a nearby M dwarf
included in the Bioverse sample, displaying a similar cycle-like
modulation.
}
\label{fig:two_cycles}
\end{figure}

Representative examples are shown in Fig.~\ref{fig:two_cycles}. The top
panel presents the nearby M dwarf GJ~1151 (Gaia DR4
786834302080370304), whose long-term photometric variability is well
reproduced by a sinusoidal modulation with a period of approximately
933 days.    GJ~1151 hosts a confirmed planet with an orbital period of
approximately 390 days \citep{2023A&A...671A..50B}.
An earlier claim of a short-period super-Earth was subsequently
challenged by \citet{2021A&A...649L..12P}.  The bottom panel shows the nearby M dwarf
LP~37-57 (Gaia DR4 1070519572033023232), displaying a similar cycle-like
modulation with a period of approximately 1323 days. LP~37-57 is included
in the Bioverse sample \citep{2023AJ....165..267H}, which consists of
nearby M dwarfs selected as promising targets for the detection and
atmospheric characterisation of terrestrial exoplanets.

\begin{table}
\caption{Cross-match between the \gaia\ DR4 magnetic-variability
catalogue and selected catalogues relevant to exoplanet studies.}
\label{tab:exo}
\centering
\begin{tabular}{lccc}
\hline
\hline
Sample & Rotation & Cycle & Flares \\
\hline
Nearby stars & 86\,721 & 29\,635 & 2646 \\
Nearby M dwarfs & 62\,584 & 21\,810 & 90 \\
Confirmed planet hosts & 2391 & 155 & 8 \\
M-dwarf planet hosts & 91 & 23 & 2 \\
\hline
\end{tabular}
\end{table}

\section{Conclusions}

We  have presented the \gaia DR4 catalogue of stellar magnetic
variability, which is based on the homogeneous analysis of \gaia epoch photometry
and radial-velocity time series. The catalogue comprises
18\,295\,881 sources and provides 17\,018\,280 photometric rotation
periods, 3\,118\,934 candidate magnetic activity cycles, 89\,355
flaring stars, and 52\,840 radial-velocity periods. Individual sources
can contribute to more than one of these categories. The results of the
rotational-modulation, magnetic-cycle, and radial-velocity analyses are
published in the \gaia Archive table
\texttt{gaiadr4.vari\_rotation\_modulation}, which also includes
colour--brightness correlation coefficients, activity indicators,
statistical parameters, and quality flags that enable users to construct
samples tailored to different scientific applications. The results of
the flare analysis are provided separately in the \gaia Archive table
\texttt{gaiadr4.vari\_flaring\_star}.

The longer observational baseline of 1866 days, together with
improvements in the processing pipeline and target-selection strategy,
has substantially expanded both the size of the catalogue and the
diversity of the stellar populations represented in it. Comparisons with
independent measurements confirm the overall reliability of the
published rotation periods. For a subset of the candidate magnetic
cycles, comparison with independent measurements provides additional
support for the inferred cycle periods. The flare detections are further
supported by comparisons with independent surveys and by the dedicated
validation of \gaia stellar flares presented by
\citet{Distefano2026flare}. The distribution of the ratio between the
radial-velocity and photometric rotation periods shows prominent peaks
at $P_{\rm RV}/P_{\rm rot}\approx1$ and $2$, indicating a close relation
between the periodic signals detected in the photometric and
radial-velocity time series.

Beyond the catalogue itself, this work provides practical tools for the
selection and interpretation of magnetically active stars. In
particular, we have introduced complementary statistical diagnostics for
assessing contamination by binary systems, together with a morphological
criterion for sources classified by both the rotational-modulation and
eclipsing-binary pipelines. These tools allow users to construct samples
with different levels of binary contamination and to identify ambiguous
sources for which the interpretation of the observed variability
requires particular caution.

The statistical power of the \gaia DR4 sample has also enabled a new
observational view of stellar magnetic activity. Including the
colour--brightness correlation as an additional dimension reveals that
the apparently continuous period--amplitude diagram is structured by two
characteristic transition amplitudes. The smooth variation of the median
colour--brightness correlation across the diagram suggests a progressive
change in the dominant magnetic structures responsible for the observed
variability, consistent with the interpretation proposed by
\citet{2008A&A...480..495M}. The size of the catalogue further makes it
possible, for the first time, to investigate this diagram systematically
as a function of stellar mass, tracing how its appearance changes across
the main sequence. The colour--brightness analysis also confirms the
presence of a distinct population of blueing variables, whose physical
origin remains uncertain.

The scientific applications presented in this work illustrate only part
of the catalogue's potential. The large samples of open-cluster members,
nearby M dwarfs, candidate magnetic cycles, flaring stars, and periodic
radial-velocity sources provide opportunities for future investigations
of stellar dynamos, rotational evolution, magnetic activity across
different stellar populations, and the impact of stellar activity on
exoplanet detection and characterisation.

The \gaia DR4 magnetic-variability catalogue represents the first
homogeneous Galactic-scale characterisation of stellar magnetic
variability, combining stellar rotation, candidate magnetic activity
cycles, flare activity, colour variability, and periodic radial-velocity
signals within a common framework. It provides a legacy dataset for
studies of stellar magnetic activity, stellar evolution, and exoplanet
host stars.


\section*{Data availability}
\label{sec:availability}

The \gaia DR4 photometric time series and the catalogue tables
\texttt{gaiadr4.vari\_rotation\_modulation} and
\texttt{gaiadr4.vari\_flaring\_stars} will be publicly available
through the ESA \gaia Archive on 2 December 2026, as part of
the \gaia DR4 release.

The epoch photometry available through the \gaia Archive has not
undergone the preprocessing steps applied within the \gaia variability
characterisation pipeline. Reproducing the results presented in this
work therefore requires applying the same sequence of processing
operators, which are mentioned in Sect.~2 and described in detail
in the \gaia DR4 documentation.

A companion GitHub repository
(\url{https://github.com/elisadistefa/A-galactic-census-of-stellar-magnetic-activity})
provides example queries and Python tools for accessing, analysing,
and visualising the released data.

\begin{acknowledgements}
\addcontentsline{toc}{chapter}{Acknowledgements}
This work has made use of data from the ESA space mission {\it \gaia}, processed by the {\it \gaia} Data Processing and Analysis Consortium (DPAC). Funding for the DPAC has been provided by national institutions participating in the {\it \gaia} Multilateral Agreement. In particular, the Italian participation in DPAC has been supported by Istituto Nazionale di Astrofisica (INAF) and the Agenzia Spaziale Italiana (ASI) through grants I/037/08/0, I/058/10/0, 2014-025-R.0, 2014-025-R.1.2015, 2018-24-HH.0 and 2025-10-HH.0 (PI M.G. Lattanzi), and grant 2025-10-HH.0 (PI M.G. Lattanzi to June 2026; PI R. Drimmel from June 2026 on) to INAF. 
The \gaia\ project and data processing have made use of: the Set of Identifications, Measurements, and Bibliography for Astronomical Data \citep[SIMBAD,][]{2000A&AS..143....9W}, the `Aladin sky atlas' \citep{2000A&AS..143...33B,2014ASPC..485..277B}, and the VizieR catalogue access tool \citep{2000A&AS..143...23O}, all operated at the Centre de Donn\'{e}es astronomiques de Strasbourg (\href{http://cds.u-strasbg.fr/}{CDS}); the software products \href{http://www.starlink.ac.uk/topcat/}{\tt TOPCAT}, \href{http://www.starlink.ac.uk/stil}{\tt STIL}, and \href{http://www.starlink.ac.uk/stilts}{\tt STILTS} \citep{2005ASPC..347...29T,2006ASPC..351..666T}; {\tt Matplotlib} \citep{Hunter:2007}; {\tt Astropy}, a community-developed core Python package for Astronomy \citep{2018AJ....156..123A}. 

We thank the anonymous referee for their careful reading and constructive comments, which helped improve the clarity of the manuscript.

\label{lastpage}
\end{acknowledgements}

  \bibliographystyle{aa} 
   \bibliography{SDRref.bib} 

\clearpage
\appendix
\section{Comparison of the rotational modulation catalogues published in
\gaia DR2, DR3, and DR4}
\label{appendix:dr3comparison}
\FloatBarrier
The rotational modulation catalogue has evolved substantially across the
\gaia data releases as a consequence of the increasing temporal baseline of
the mission and the continuous development of the analysis pipeline. Since
magnetic cycles and flare detections are introduced for the first time in
DR4, this appendix focuses exclusively on the rotational-modulation
catalogues published in DR2, DR3, and DR4.

The \gaia rotational modulation catalogues released in DR2, DR3, and DR4
contain 147\,535, 474\,026, and 17\,018\,280 sources, respectively. To
assess the continuity of the catalogue across releases, we compared the
source lists published in the three releases. A total of 33\,767 sources
are common to DR2 and DR3, while 88\,169 DR2 sources are recovered in DR4.
Similarly, 292\,101 sources are common to DR3 and DR4, corresponding to
approximately 62\% of the rotational-modulation candidates published in
DR3. In addition, 56\,267 sources present in DR2 but not recovered in DR3
reappear in DR4. The catalogues are therefore not nested subsets of one
another, reflecting both the changing observational baseline and the
evolution of the processing and selection criteria between releases.

\begin{figure}
\centering
\includegraphics[width=\columnwidth]{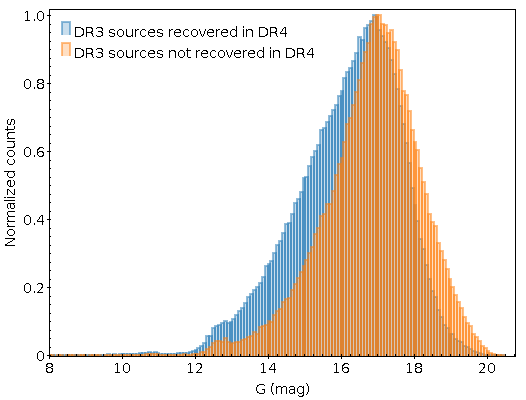}
\caption{Normalised \gaia $G$-magnitude distributions for the
rotational-modulation sources published in \gaia DR3. Blue (yellow) corresponds to
DR3 sources also recovered (not recovered) in the \gaia DR4 rotational-modulation catalogue.}
\label{fig:dr3_mag}
\end{figure}

We investigated in more detail the DR3 sources that are not present in the
DR4 rotational-modulation catalogue. Hereafter, `recovered' sources refer
to DR3 sources also present in the DR4 catalogue, while `non-recovered'
sources are those for which a rotation period was published in DR3 but
which are absent from the DR4 catalogue. Figure~\ref{fig:dr3_mag} compares
the magnitude distributions of these two populations. The non-recovered
sources are systematically fainter, with a mean magnitude of approximately
$G\approx16.8$\,mag, compared with $G\approx16.0$\,mag for the recovered
population. At these magnitudes, the detection of rotational signals is
more sensitive to photometric noise and to changes in the available time
series and selection criteria. In particular, the DR4 pipeline adopted a
more stringent FAP threshold than previous releases,
which can affect the recovery of signals close to the detection threshold.

To investigate whether the DR3 periods of sources not recovered in DR4
are nevertheless consistent with independent measurements, we compared
them with the external rotational-period catalogues described in
Sect.~\ref{sec:lit_validation}. For these sources, the comparison uses the
rotation period published in \gaia DR3, although the source itself is no
longer present in the DR4 rotational-modulation catalogue. The DR3 sources
subsequently recovered in DR4 were also included as a reference sample,
allowing the agreement fractions of the non-recovered population to be
placed in context.

\begin{figure}
\centering
\includegraphics[width=\columnwidth]{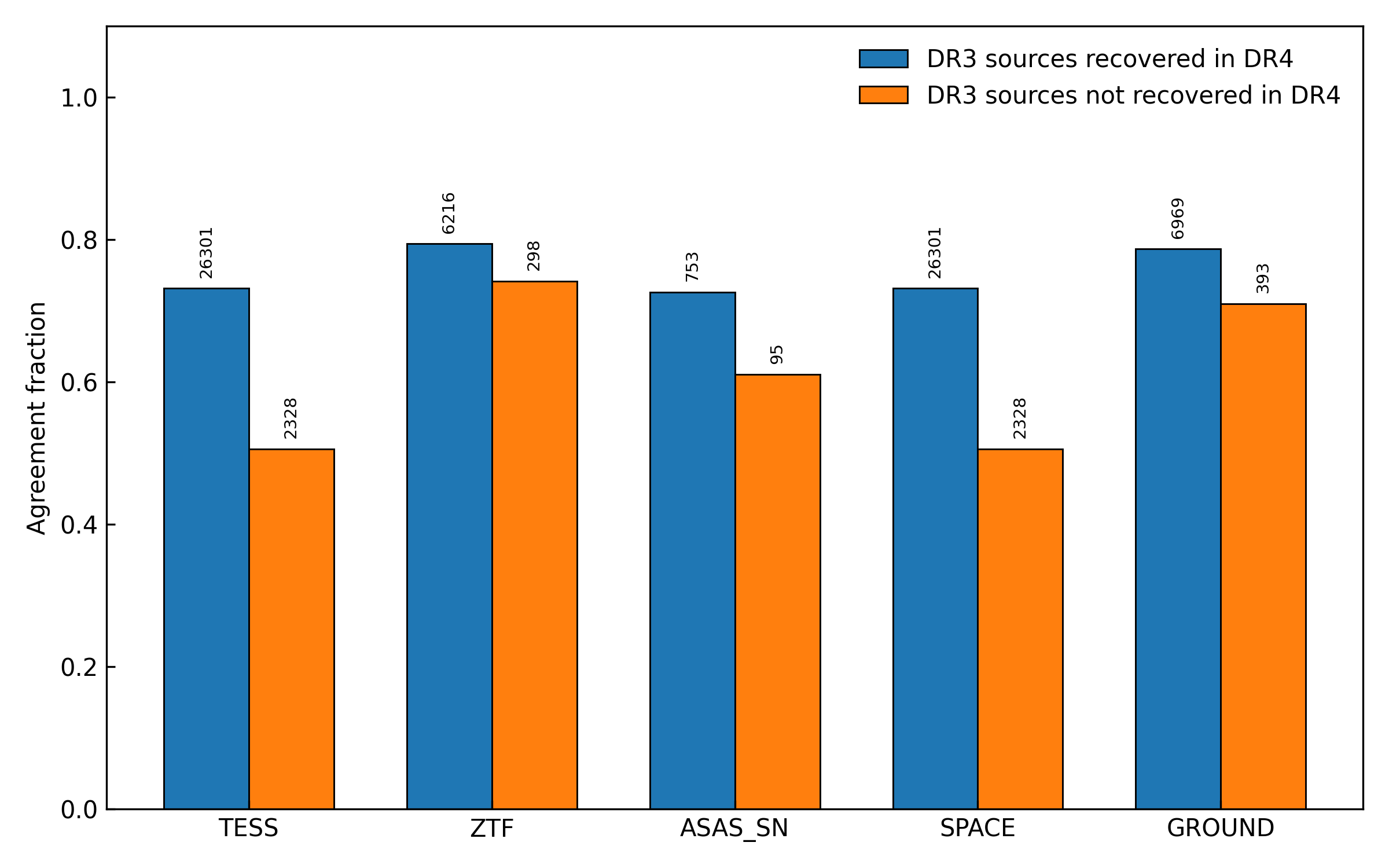}
\caption{Agreement between rotation periods published in \gaia DR3 and
the external rotational-period catalogues described in
Sect.~\ref{sec:lit_validation}. Blue bars show the DR3 sources subsequently
recovered in the \gaia DR4 rotational modulation catalogue and provide a
reference for the comparison. Orange bars show the DR3 sources not
recovered in DR4.  The numbers above the bars
indicate the size of the corresponding cross-matched samples.}
\label{fig:dr3_match}
\end{figure}

The resulting agreement fractions are shown in
Fig.~\ref{fig:dr3_match}. For the reference sample of DR3 sources
subsequently recovered in DR4, the agreement fractions are approximately
73\%, 79\%, and 73\% for TESS, ZTF, and ASAS-SN, respectively, adopting
the same 20\% relative tolerance used in
Sect.~\ref{sec:lit_validation}. The corresponding fractions for the DR3
sources not recovered in DR4 are lower, at approximately 51\%, 74\%, and
61\%, respectively. The same behaviour is seen when the comparisons are
grouped into space- and ground-based surveys: the agreement fractions are
systematically lower for the non-recovered population than for the
reference sample, but still reach approximately 50\% and 71\%,
respectively. Thus, despite their non-recovery in DR4, a large fraction of
these sources have DR3 rotation periods that agree with independent
literature measurements. Their absence from the DR4 rotational-modulation
catalogue does not therefore necessarily imply that the period previously
published in DR3 was incorrect.

These results also illustrate why the catalogue overlaps alone cannot be
used to derive false-positive or missed-detection rates. The presence or
absence of a source in a given release depends not only on the underlying
rotational signal, but also on the photometric time series available in
that release and on the detection and selection criteria adopted by the
corresponding processing. The 56\,267 DR2 sources that were absent from
DR3 but reappear in DR4 provide a clear example of this non-monotonic
catalogue membership. Taken together with the literature comparison, this
shows that catalogue membership can change between releases without
providing, on its own, evidence for or against the validity of a previously
published rotation period.

Relaxing some of the DR4 selection thresholds could in principle recover
a fraction of the DR3 sources that are absent from the DR4 catalogue.
The number of additional DR3 sources recovered in this way could be
quantified directly. However, relaxing the thresholds would also increase
the number of false detections, and the magnitude of this increase cannot
be estimated from the catalogue overlap alone. Assessing whether the gain
in completeness would outweigh the corresponding loss in reliability
would require a dedicated analysis using independent validation samples,
such as external rotational-period catalogues. Such an optimisation could
be considered for future releases.

\section{Assessing and reducing binary contamination}
\label{sec:external_classification}

Binary systems represent the principal source of astrophysical ambiguity in
the \gaia DR4 rotational modulation catalogue. In this appendix we first
assess the impact of binary contamination through comparisons with
independent external classifications and then present practical statistical
and morphology-based diagnostics that allow users to construct cleaner
samples of likely single active stars.

\subsection{External classifications}

To assess the astrophysical purity of the catalogue, we cross-matched the
\gaia DR4 rotational-modulation catalogue with the variability
classifications provided by the ASAS-SN and ZTF surveys and  with the
possible-binary flag available in the TARS catalogue derived from TESS
observations.

For the ASAS-SN and ZTF comparison, the published variability classes were
grouped into four broad categories: rotational variables, eclipsing
binaries, pulsating variables, and other/unknown objects. The rotational
category includes ROT (rotational variables), YSO (young stellar objects),
BYDRA (BY Draconis variables), RSCVN (RS Canum Venaticorum variables),
and UV (UV Ceti-type flare stars). The eclipsing-binary category
comprises EA (Algol-type), EB (Beta Lyrae-type), and EW (W Ursae
Majoris-type) eclipsing binaries. Pulsating variables include DSCT
(Delta Scuti), HADS (high-amplitude Delta Scuti), RRAB (RR Lyrae
fundamental-mode), RRC (RR Lyrae first-overtone), RRD (RR Lyrae
double-mode), and CWB (type II Cepheids of the W Virginis subclass).
All remaining classifications, including generic variability types
such as VAR (unspecified variables) and SR (semi-regular variables),
were grouped into the other/unknown category.

\begin{figure*}
\centering
\sidecaption
\includegraphics[width=12 cm]{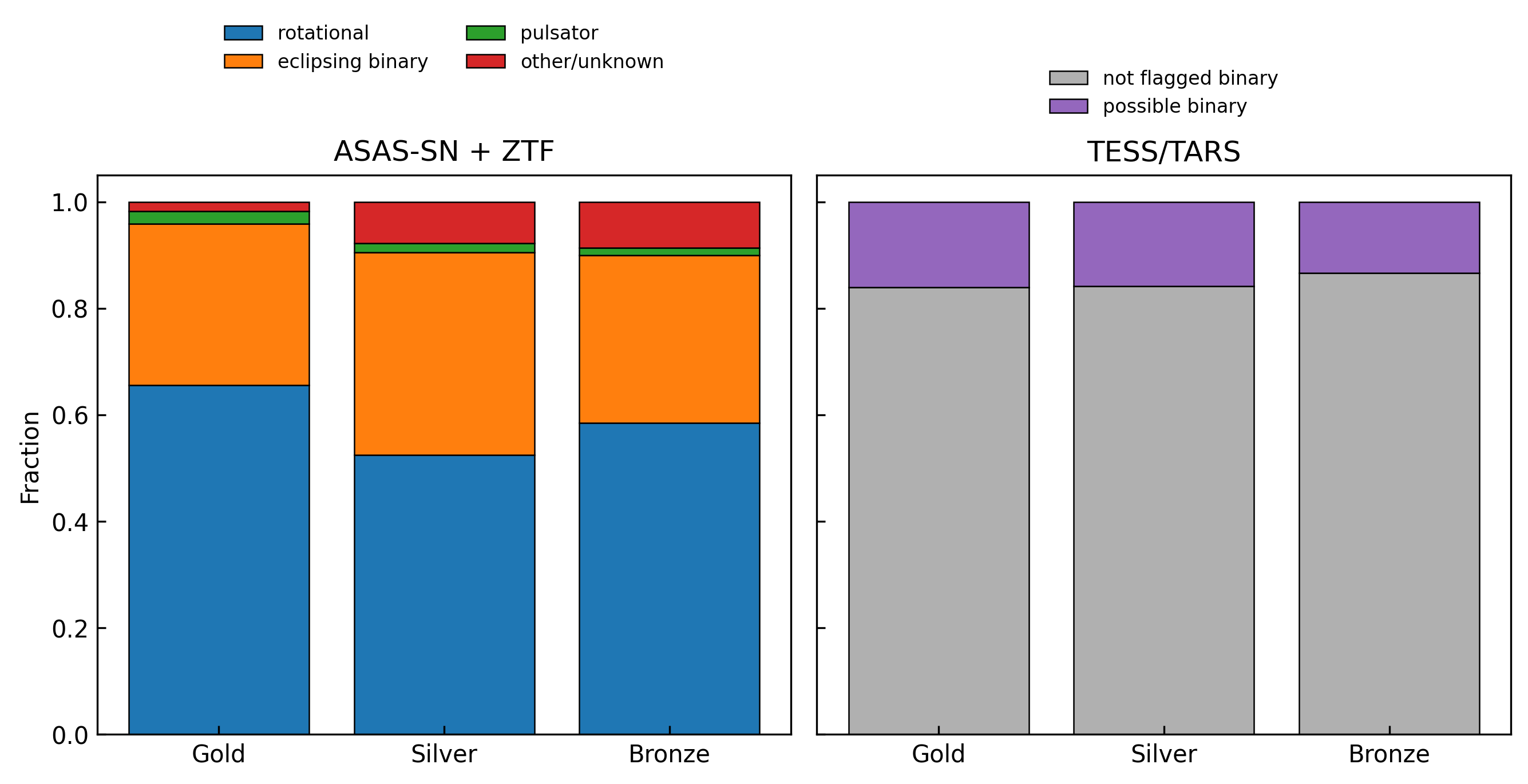}
\caption{
Comparison of the \gaia DR4 rotational-modulation catalogue and
independent external classifications. \textit{Left}: Fractions of matched
sources classified as rotational variables, eclipsing binaries,
pulsating variables, or other/unknown objects according to the ASAS-SN
and ZTF surveys. \textit{Right}: Fraction of sources assigned the TARS
possible-binary flag. 
}
\label{fig:varclass}
\end{figure*}

Figure~\ref{fig:varclass} summarises the resulting class distributions for
the Gold, Silver, and Bronze samples.
Rotational variables constitute the dominant external classification in all
three catalogue tiers, accounting for approximately 66\%, 52\%, and 59\%
of the matched sources in the Gold, Silver, and Bronze samples,
respectively. Pulsating variables represent only a minor fraction of the
sample ($\sim$1--3\%), indicating that contamination from pulsating stars
is negligible.

The principal source of ambiguity arises from eclipsing-binary
classifications, which account for approximately 30\%, 38\%, and 32\% of
the matched sources in the Gold, Silver, and Bronze samples,
respectively. These fractions should not be interpreted as direct estimates
of contamination because magnetically active binary systems may
simultaneously exhibit eclipses, ellipsoidal variability, and rotational
spot modulation, making them genuine targets of the
rotational-modulation pipeline. Furthermore, eclipsing binaries generally
produce larger photometric amplitudes and more stable light curves than
spotted stars, making them easier to detect and classify in surveys such as
ASAS-SN and ZTF.

The other/unknown category contributes only a minor fraction of the matched
sample, amounting to approximately 2\% for the Gold sample and about 8\%
for the Silver and Bronze samples. It is dominated by generic variability
classes that can include genuine rotational variables whose evolving light
curves could not be unambiguously classified by the external surveys.

The right-hand panel of Fig.~\ref{fig:varclass} reports the fraction of
sources assigned the TARS possible-binary flag. Approximately 16\%, 16\%,
and 13\% of the Gold, Silver, and Bronze samples, respectively, are
flagged as possible binaries.

Overall, the external classifications consistently indicate that
rotational variables dominate all three catalogue tiers, while binary
systems constitute the principal source of astrophysical ambiguity. The
following sections present empirical statistical and morphology-based
diagnostics that allow users to reduce this contamination according to the
purity requirements of their scientific application.

\subsection{Statistical light-curve diagnostics}
\label{sec:diagnostics}

To help users reduce contamination from eclipsing binaries, we evaluated
the diagnostic power of several statistical parameters available in the
\gaia archive. The analysis was performed using the reference sample
described in Sect.~\ref{sec:external_classification}, constructed from
sources with consistent classifications in the ASAS-SN and ZTF
catalogues.

\begin{figure*}
\centering
\includegraphics[width=\textwidth]{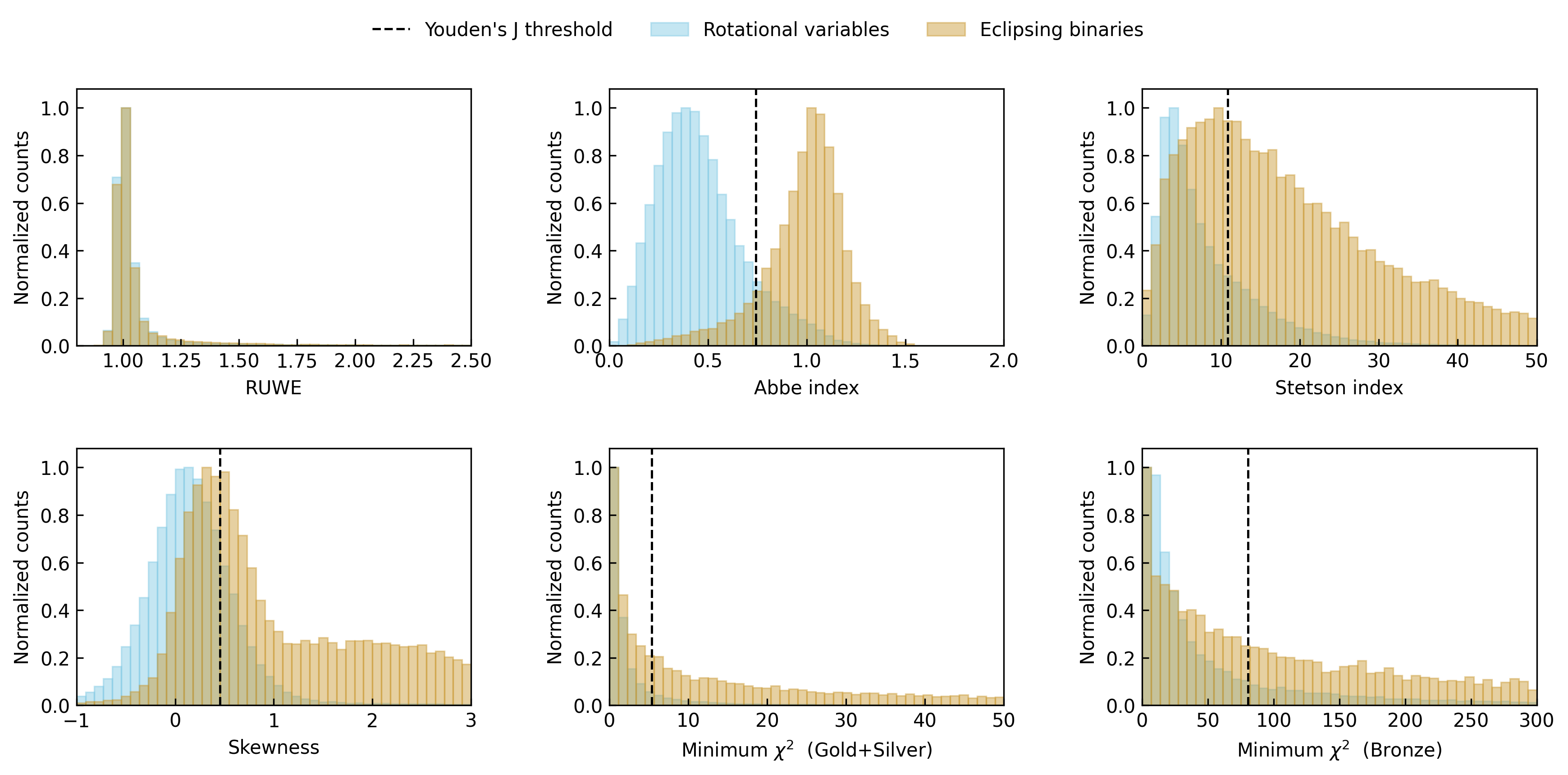}
\caption{
Distributions of the statistical diagnostics investigated for rotational
variables and eclipsing binaries in the reference sample constructed
from the ASAS-SN and ZTF classifications. Each histogram is independently
normalised to facilitate comparison of the distribution shapes. The
dashed vertical lines indicate the thresholds corresponding to the
maximum of Youden's $J$ statistic. Separate thresholds are shown for the
\texttt{minchi} statistic in the Gold+Silver and Bronze samples because
the parameter was computed differently in the two catalogue subsets.
}
\label{fig:diagnostic_parameters}
\end{figure*}

For each parameter, we computed a receiver operating characteristic (ROC)
curve, which describes the trade-off between the true-positive and
false-positive rates obtained by varying the classification threshold.
The corresponding area under the curve (AUC) provides a measure of the
overall discriminating power of the parameter: an AUC of 0.5 corresponds
to no discrimination between the two populations, whereas an AUC of 1
indicates perfect separation. A representative threshold was determined
by maximising Youden's $J$ statistic \citep{Youden1950},

\begin{equation}
J = {\rm sensitivity} + {\rm specificity} - 1,
\end{equation}

\noindent\ which identifies the threshold providing the best balance between
sensitivity and specificity when the two are given equal weight. The
resulting AUC values and thresholds are summarised in
Table~\ref{tab:diagnostic_parameters}, while the corresponding parameter
distributions are shown in Fig.~\ref{fig:diagnostic_parameters}.

Among the investigated quantities, the Abbe index provides by far the
best discrimination between rotational variables and eclipsing binaries,
with an AUC of 0.939. For a time-ordered $G$-band series
$\{G_i\}_{i=1}^{N}$, the Abbe index is defined as

\begin{equation}
\mathcal{A} =
\frac{\displaystyle\sum_{i=1}^{N-1}(G_{i+1}-G_i)^2}
     {\displaystyle 2\sum_{i=1}^{N}(G_i-\overline{G})^2},
\end{equation}

\noindent where $\overline{G}$ is the mean magnitude. It compares the
point-to-point variations of the time series with its overall variance
and therefore characterises the degree of correlation between consecutive
observations. Among the remaining light-curve statistics, the skewness
provides the second-best discrimination, with an AUC of 0.848, and
measures the asymmetry of the distribution of the observed magnitudes.
The single-band Stetson $J$ index, which measures correlated deviations
from the mean among observations closely separated in time, taking their
photometric uncertainties into account \citep{1996PASP..108..851S}, gives an AUC
of 0.789. The Abbe index, skewness, and Stetson index are computed by the
general \gaia variability processing and are available in the
\texttt{gaiadr4.vari\_summary} table \citep{DR4-DPACP-255}.

These light-curve statistics should, however, be interpreted in the
context of the sparse and irregular \gaia temporal sampling, which varies
across the sky according to the scanning law. Since their values are
derived from the observed time series, incomplete sampling of a periodic
signal can affect their ability to characterise its intrinsic light-curve
morphology and, consequently, their discriminating power.

The \texttt{minchi} statistic is produced specifically by the
rotational-modulation pipeline and is available in the
\texttt{gaiadr4.vari\_rotation\_modulation} table. It corresponds to
the minimum $\chi^2$ value among the sinusoidal fits performed by the
pipeline. For Gold and Silver sources it was computed from the set of
140\,d segments used to determine the rotation period, whereas for
Bronze sources it was computed from the fit to the entire time series.
Consequently, separate thresholds are required for the two catalogue
subsets. The resulting AUC values are 0.779 and 0.786 for Gold+Silver and
Bronze sources, respectively.

Finally, we considered the re-normalised unit weight error (RUWE), provided
in the \texttt{gaiadr4.gaia\_source} table. The RUWE measures the goodness
of fit of the \gaia single-source astrometric solution and has been widely
used to identify unresolved stellar systems producing detectable
astrometric perturbations \citep{Belokurov2020}. In particular, orbital
motion can perturb the photocentre of an unresolved binary, with the
amplitude of the astrometric signature depending on the orbital
separation, distance, and mass and luminosity ratios of the components.
RUWE might therefore be expected to provide additional information for
identifying binary contaminants. In our reference sample, however, it
shows essentially no discriminating power between eclipsing binaries and
rotational variables, with an AUC of 0.507. This is not necessarily
unexpected, since the detectability of eclipses and that of astrometric
perturbations depend on different properties of the binary system.
Eclipsing binaries can show prominent photometric signatures without
producing a sufficiently large astrometric perturbation to result in an
excess RUWE. Moreover, an excess RUWE is not specific to eclipsing
systems and can also arise from other effects \citep{Belokurov2020}.

For practical use, all the diagnostics investigated here can be retrieved
directly from the \gaia archive: \texttt{minchi} from
\texttt{gaiadr4.vari\_rotation\_modulation}, the Abbe index, Stetson
index, and skewness from \texttt{gaiadr4.vari\_summary}
\citep{DR4-DPACP-255}, and RUWE from
\texttt{gaiadr4.gaia\_source}. These quantities can be combined through
the \gaia source identifier to construct catalogue selections tailored to
the desired balance between completeness and purity. The thresholds
listed in Table~\ref{tab:diagnostic_parameters} should not, however, be
interpreted as universal boundaries between the two classes. Rotational
spot modulation and binary-induced variability can coexist in close
binary systems, and selections designed to reduce eclipsing-binary
contamination may therefore also reject some genuinely magnetically active
binaries.

\begin{table}
\caption{AUC values and thresholds maximising Youden's $J$
statistic for the statistical diagnostic parameters used to
distinguish rotational variables from eclipsing binaries.}
\label{tab:diagnostic_parameters}
\centering
\begin{tabular}{lcc}
\hline\hline
Parameter & AUC & Threshold\\
\hline
Abbe index                    & 0.94 & 0.74\\
Skewness                      & 0.82 & 0.48\\
Stetson index                 & 0.79 & 10.87\\
\texttt{minchi} (Gold+Silver) & 0.84 & 5.37\\
\texttt{minchi} (Bronze)      & 0.78 & 72.95\\
RUWE                          & 0.51 & 1.01\\
\hline
\end{tabular}
\end{table}

\subsection{Sources classified as both rotational-modulation variables and eclipsing binaries}
\label{sec:rotmod_eb_overlap}

A total of 85\,552 \gaia DR4 sources are classified simultaneously as
rotational-modulation variables and eclipsing binaries by the
corresponding variability pipelines. This overlap does not necessarily
imply a misclassification by either pipeline. Eclipsing and ellipsoidal
binary systems can produce periodic signals that are also detected by the
rotational-modulation pipeline, while rotational modulation can produce
light-curve morphologies that also receive a solution from the
eclipsing-binary pipeline.

\begin{figure}
\centering
\includegraphics[width=0.85\columnwidth]{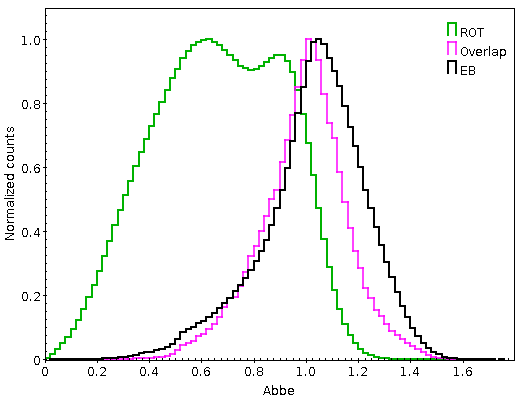}
\caption{
Normalised distribution of the \gaia Abbe index for sources classified
exclusively by the rotational-modulation pipeline (rotational modulation only),
exclusively by the eclipsing-binary pipeline (EB only), and by both
pipelines (overlap).
}
\label{fig:overlap_abbe}
\end{figure}

Figure~\ref{fig:overlap_abbe} compares the distribution of the \gaia Abbe
index for sources classified exclusively by the rotational-modulation
pipeline (rotational modulation only), exclusively by the eclipsing-binary pipeline
(EB only), and by both pipelines (overlap). The overlap population shows
an intermediate distribution between the two reference samples,
consistent with a heterogeneous population spanning a broad range of
light-curve morphologies.

For sources in the overlap sample, the eclipsing-binary solution provides
additional information on the morphology of the folded light curve.
We therefore defined a simple morphology-based criterion using the
duration of the primary eclipse,
\texttt{derived\_primary\_ecl\_duration}. This parameter characterises
the phase extent of the feature identified as the primary eclipse by the
eclipsing-binary pipeline, providing a simple way to distinguish
relatively localised eclipse-like features from broader variations.

Sources with
\[
\texttt{derived\_primary\_ecl\_duration}<0.25
\]
are assigned an EB-like morphology, whereas sources with
\[
\texttt{derived\_primary\_ecl\_duration}\geq0.30
\]
are assigned a rotational-like morphology. Sources in the intermediate
range
\[
0.25\leq
\texttt{derived\_primary\_ecl\_duration}<0.30
\]
are conservatively assigned an uncertain morphology. These boundaries
are intended as practical morphological cuts rather than as physically
defined divisions between eclipsing binaries and rotational variables.
The interval between the two thresholds provides a conservative buffer
between the two adopted morphological regimes.

Among the 85\,552 overlap sources with an available primary-eclipse
duration, 49\,111 (57.4\%) are assigned an EB-like morphology,
25\,872 (30.2\%) a rotational-like morphology, and 9505 (11.1\%)
an uncertain morphology. For the remaining 1064 sources, no
primary-eclipse duration is available and no morphology-based
classification is assigned.

The distinction introduced here is morphological rather than physical.
In particular, ellipsoidal variability in close binary systems can
produce smooth double-wave light curves resembling rotational modulation,
especially when the two minima have similar depths. Conversely,
rotational modulation can produce complex or double-wave light curves
that may receive an eclipsing-binary solution. The rotational-like
category should therefore be interpreted as identifying a smooth, broad
light-curve morphology rather than as establishing a rotational origin
for the observed variability.

\begin{figure}
\centering
\includegraphics[width=\columnwidth]
{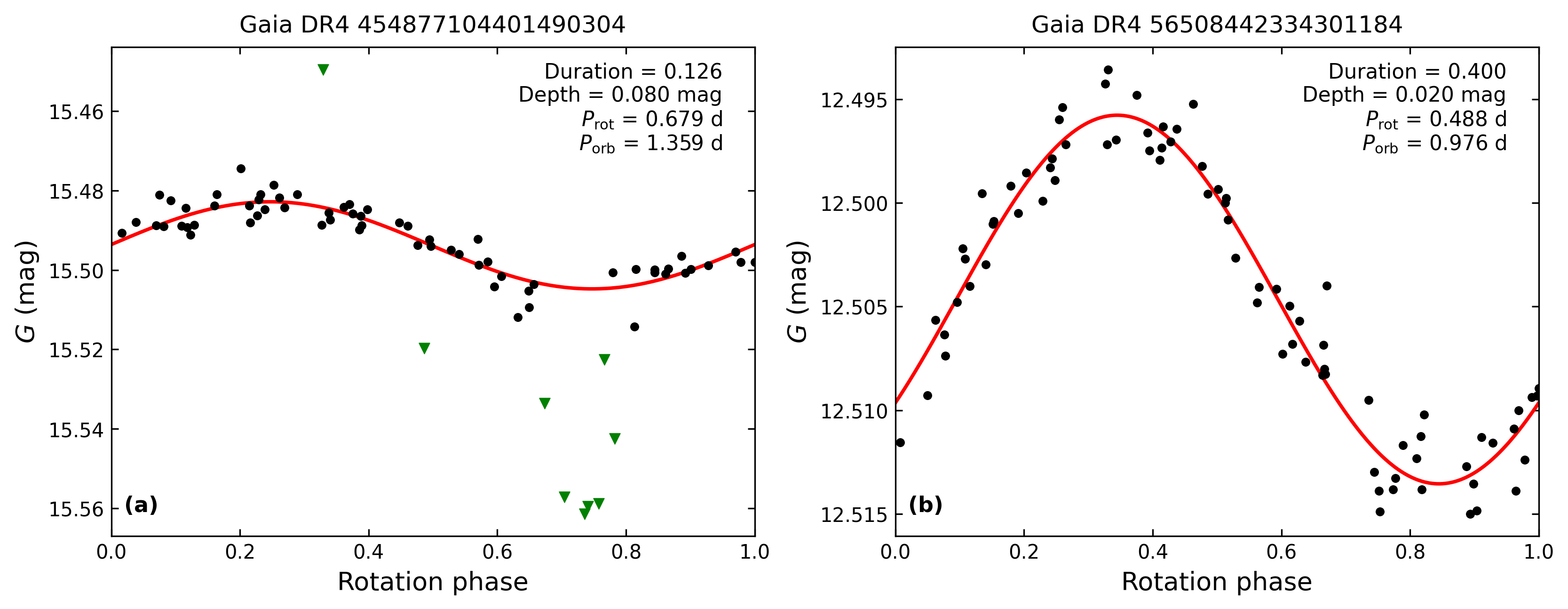}
\caption{
Examples from the overlap between the rotational-modulation and
eclipsing-binary catalogues. Black points show the complete \gaia
$G$-band time series folded with the rotation period,. Red
curves represent the sinusoidal models fitted by the
rotational-modulation pipeline.
\textit{Left:} Gaia DR4 454877104401490304, a clear eclipsing-binary case
with a narrow primary eclipse. Measurements rejected by the
rotational-modulation pipeline are highlighted in green; most
measurements sampling the primary eclipse are rejected.
\textit{Right:} Gaia DR4 56508442334301184 (HAT 307-02888), identified in the literature
as a rotational variable in the Pleiades field, showing a smooth,
nearly sinusoidal \gaia light curve that also receives an
eclipsing-binary solution.
}
\label{fig:overlap_examples}
\end{figure}

Figure~\ref{fig:overlap_examples} illustrates two examples from the
rotational modulation--EB overlap sample. The first is a clear eclipsing-binary case
that is also detected by the rotational-modulation pipeline, whereas
the second shows a smooth, nearly sinusoidal light curve associated with
a source previously identified as a rotational variable. In each panel,
the black points show the complete \gaia $G$-band time series folded with
the rotation period, while the red curve represents the sinusoidal model
fitted by the rotational-modulation pipeline.

The left panel shows Gaia DR4 454877104401490304, whose folded light curve
exhibits a narrow primary eclipse. Most measurements sampling the eclipse
satisfy the outlier-rejection criterion described in
Sect.~\ref{sec:rotmod} and are therefore rejected by the
rotational-modulation analysis; these measurements are highlighted in
green in Fig.~\ref{fig:overlap_examples}. The rotational-modulation
pipeline recovers $P_{\rm rot}=0.679$\,d, while the eclipsing-binary
solution gives $P_{\rm orb}=1.359$\,d. Its primary-eclipse duration of
0.126 places the source in the EB-like category.

The right panel shows Gaia DR4 56508442334301184 (HAT 307-02888), identified in the
literature as a rotational variable in the Pleiades field
\citep{2010MNRAS.408..475H}. Its \gaia light curve is smooth and nearly
sinusoidal but also receives a solution from the eclipsing-binary
pipeline. The rotational-modulation pipeline recovers
$P_{\rm rot}=0.488$\,d, while the eclipsing-binary solution gives
$P_{\rm orb}=0.976$\,d. Its broad primary-eclipse duration of 0.400
places the source in the rotational-like category.

These examples illustrate the different situations that can contribute
to the overlap between the two catalogues and the limitations of
assigning a physical interpretation from light-curve morphology alone.
The criterion introduced here is therefore intended as a practical
morphological characterisation of the overlap sample rather than as a
definitive physical classification. 


%


%

\end{document}